\documentclass[a4paper,11pt]{article}
\pdfoutput=1
\usepackage{jheppub}
\usepackage{amsmath,amssymb}
\usepackage{booktabs}
\usepackage{xcolor}
\usepackage{float}

\usepackage{tabularx}
\newcommand{\dd}{\mathrm{d}}
\newcommand{\ii}{\mathrm{i}}
\newcommand{\pa}{\partial}
\newcommand{\eps}{\epsilon}

\newcommand{\cD}{\mathcal{D}}
\newcommand{\N}{\mathcal{N}}
\newcommand{\Pc}{\Pi^{\rm c}}
\newcommand{\vk}{\mathbf{k}}
\newcommand{\cA}{\mathcal{A}}
\newcommand{\cB}{\mathcal{B}}
\newcommand{\cE}{\mathcal{E}}

\title{Higher-form dualities for 2+1-dimensional stochastic fluids}
\author[a]{Avik Banerjee,}
\author[a]{Emanuele Falchi,}
\author[a]{Francisco Pe\~na-Ben\'itez}
\author[a]{and Piotr Sur\'owka}
\affiliation[a]{Institute of Theoretical Physics, Wroc\l{}aw University of Science and Technology,\\ 50-370 Wroc\l{}aw, Poland}

\emailAdd{avik.banerjee@pwr.edu.pl}
\emailAdd{emanuele.falchi@pwr.edu.pl}
\emailAdd{francisco.pena-benitez@pwr.edu.pl}
\emailAdd{piotr.surowka@pwr.edu.pl}

\abstract{
We show that the fluctuating hydrodynamics of an ordinary dissipative fluid can be written exactly as a (non-uniform) higher-form gauge theory. This holds at linear order and in the classical limit. We consider two cases, first a U(1) charge diffusion and then relativistic viscous fluids. We start from the Schwinger–Keldysh effective field theory and introduce the full fluctuating flux through a Gaussian rewriting. Integrating out the response fields then imposes the conservation laws as exact constraints on every fluctuating configuration. We solve these constraints with dual potentials, so that conservation holds off shell as a Bianchi identity. For charge diffusion in 2+1 dimensions, the dual is an abelian gauge field whose magnetic field is the charge density. Its local action is purely imaginary and has no Maxwell or Chern–Simons term. The dual has an electric 1-form symmetry, whose current is the winding current of the response Goldstone. For a relativistic viscous fluid, symmetry of the stress tensor turns the vector-valued dual one-forms into a symmetric tensor with linearized diffeomorphism invariance. The stress tensor is its linearized Einstein tensor, and the energy density is the linearized curvature of the spatial metric. The dual action is again only the dissipative Gaussian weight, and its electric sector realizes a dipole-like higher-form symmetry. 
We check that the dual theories reproduce the hydrodynamic modes, spectra and static susceptibilities. We also show that dynamical KMS symmetry, and hence detailed balance, holds in the dual description. Finally, we discuss relations to fracton–elasticity duality, to the open-system particle–vortex duality, and to the compact KPZ duality.
}

\keywords{Global Symmetries, Effective Field Theories, Stochastic Processes, Duality in Gauge Field Theories}

\begin{document}
\maketitle
\flushbottom

\section{Introduction}
\label{sec:intro}

Generalized, or higher-form, global symmetries~\cite{Nussinov:2009symmetry,Gaiotto:2014kfa} (for reviews see \cite{McGreevy:2022oyu,Gomes:2023ahz}) have changed how effective field theories are organized. A $p$-form symmetry acts on operators supported on $p$-dimensional objects. It is generated by a conserved $(p+1)$-form current or, equivalently, by a closed form of complementary degree. Hydrodynamics was one of the first places where this point of view paid off outside high-energy theory. Grozdanov, Hofman and Iqbal showed that magnetohydrodynamics is most naturally formulated as the hydrodynamics of a 1-form symmetry, whose conserved 2-form current counts magnetic flux lines~\cite{Grozdanov:2016tdf}. In that formulation the Maxwell field disappears from the description. The variables are the conserved currents and their thermodynamic conjugates, and the higher-form symmetry organizes the constitutive relations and the dissipative transport. Later work developed dissipative hydrodynamics with higher-form symmetry more generally~\cite{Hernandez:2017mch,Armas:2018ibg}, recast magnetohydrodynamics as the superfluid phase of a 1-form symmetry~\cite{Armas:2018zbe}, and constructed Schwinger--Keldysh effective actions for fluids with 1-form symmetry~\cite{Glorioso:2018kcp,Vardhan:2024qdi} and for dissipative photons and light in a medium~\cite{Salcedo:2024smn,Yoshimura:2026}. The same logic has since been applied to dynamical defects and transverse sound~\cite{Grozdanov:2018ewh}, to viscoelasticity~\cite{Armas:2019sbe}, and to superfluids and Goldstone physics~\cite{Hofman:2018lfz,Delacretaz:2019brr}.

These developments concern systems that \emph{possess} a higher-form symmetry. In this paper we take the converse point of view and show that \emph{ordinary} diffusion and dissipative fluid dynamics , both admit a higher-form formulation. At linear order and in the classical limit, the fluctuating hydrodynamics of such  fluids can be rewritten as a local gauge theory. Its conservation laws hold identically, as Bianchi identities of the dual potential, and its equations of motion are the conservation of emergent higher-form currents.

For charge diffusion, a closely related duality has very recently been proposed from the microscopic side. Xu and Fisher~\cite{Xu:2026pvd} start from the Lindbladian dynamics of a two-dimensional quantum rotor model and propose a particle--vortex duality for the hydrodynamic regime that emerges at late times. Their setting builds on the strong-to-weak spontaneous symmetry breaking (SW-SSB) picture in open quantum systems~\cite{Huang:2024rml,Hauser:2026}. They show that charge diffusion, Hohenberg--Halperin model-F dynamics~\cite{Hohenberg:1977ym} following SW-SSB of the strong U(1) charge symmetry, is dual to model-A dynamics of an emergent electric 1-form symmetry. In that dual, the diffusing charge density is the magnetic flux of a dual gauge field. They also anticipate an extension of their framework to the Navier--Stokes equation. The present paper reaches the same structure from the opposite end: we start from the hydrodynamic effective field theory itself rather than from a microscopic Lindbladian. Within the classical, linearized regime this gives an exact dual action rather than equations of motion. It also extends the construction from diffusion to a viscous fluid with sound and shear.

The starting point is Hodge duality. In $D$ spacetime dimensions a conserved current $J^\mu$ is the same thing as a closed $(D-1)$-form $\star J$. On a contractible patch this form is exact, $\star J=\dd b$, with $b$ a $(D-2)$-form gauge field. Charge conservation is then not an equation of motion but the Bianchi identity $\dd^2b=0$: it holds off shell, on every configuration. In $D=2+1$ the potential is an ordinary one-form. The charge density is its magnetic field, $n=B/2\pi$, and the current is its electric field, as in particle--vortex duality and in the dual gauge theories of superfluids and crystals~\cite{Dasgupta:1981zz,Fisher:1989zza,Kleinert:1989,Beekman:2016szb}. Dualities of this type have also been carried out of equilibrium, most notably in the electrodynamic dual of vortices in driven--dissipative condensates~\cite{Wachtel:2016edu,Sieberer:2016lat}. Any action that depends on the potential only through its field strength is invariant under shifts $b\to b+\lambda$ with $\dd\lambda=0$, a 1-form symmetry of the dual. The conservation law of the original theory and the topological conservation law of the dual are then the same statement.

For ideal or equilibrium systems this rewriting is standard, and the dual action is a Maxwell or Chern--Simons term. It is much less obvious that it survives dissipation and noise. In a dissipative system the current is not a function of the densities: it is a constitutive part plus a fluctuating part. Its conservation is enforced in the Schwinger--Keldysh (SK) effective field theory~\cite{Crossley:2015evo,Glorioso:2018wxw,Chen-Lin:2018kfl,Haehl:2015uoc,Esposito:2026diu} by the response (``advanced'') fields, which act as Lagrange multipliers. In the classical limit the SK action reduces to the Martin--Siggia--Rose--Janssen--De~Dominicis (MSR) functional~\cite{Martin:1973zz,Janssen:1976,DeDominicis:1976} of fluctuating hydrodynamics~\cite{LandauLifshitzFM,Kovtun:2012rj,Delacretaz:2026owo}. The question this paper answers is therefore: \emph{if the full fluctuating, dissipative current is traded for a dual potential, what field theory does the potential obey?}

We answer it at linear order and at the classical level, for two systems in flat $2+1$-dimensional spacetime. The first is diffusion of a single conserved charge. The second is a relativistic viscous fluid with shear and bulk viscosity and no additional conserved charge. The same four steps work in both cases:
\begin{enumerate}
\item[(i)] \emph{First-order form.} A Gaussian (Hubbard--Stratonovich) rewriting introduces the full fluctuating flux, so that the response fields appear only linearly, multiplying a divergence.
\item[(ii)] \emph{Integrate out the response fields.} This imposes the conservation law as a delta functional on every fluctuating configuration, not merely on the saddle point.
\item[(iii)] \emph{Solve the constraint.} On a contractible patch, the conserved object is written in terms of a dual potential, and the conservation law becomes its Bianchi identity.
\item[(iv)] \emph{Substitute.} The Gaussian weight of the flux, written in terms of the dual potential, is a local dual action.
\end{enumerate}
Steps (ii) and (iii) are the heart of the higher-form rewriting. The role of the response field as a Lagrange multiplier is handed over to an identity of the dual potential, and a dynamical equation becomes a topological one.

For diffusion the result is an abelian gauge field $b_\mu$ with a local, purely imaginary action, eq.~\eqref{eq:diff-Sdual}. The action has no Maxwell or Chern--Simons term; its only weight is dissipative. It depends on $b_\mu$ only through the field strength, so it carries the 1-form shift symmetry of the dual.

For the viscous fluid the higher-form structure is richer. For each fixed $\nu$, $T^{\mu\nu}$ is a conserved current. Energy--momentum conservation alone therefore gives one dual one-form for each translation, a vector-valued gauge field $b_\beta{}^\nu$. Symmetry of $T^{\mu\nu}$ is an additional conservation law, and imposing it collapses $b_\beta{}^\nu$ to a symmetric tensor $h_{\mu\nu}$ with the gauge symmetry of linearized diffeomorphisms. The stress tensor is the linearized Einstein tensor of $h_{\mu\nu}$, eq.~\eqref{eq:T-from-h}, and the energy density is the linearized curvature of the spatial metric. Energy--momentum conservation is the linearized Bianchi identity of gravity. The dual action, eq.~\eqref{eq:fluid-Sdual}, is entirely the dissipative Gaussian weight, and all dynamics of the dual, sound included, comes from dissipation and noise. This is a property of fluids rather than of dimension: shear stress in a fluid carries no energy, so the dual has no reversible kinetic term, exactly as the diffusion dual has no Maxwell term. In $2+1$ dimensions a separate fact makes this natural: linearized gravity has no local degrees of freedom, so an Einstein--Hilbert term would propagate nothing. The momentum part of this structure is the symmetric tensor gauge theory of fracton--elasticity duality~\cite{Pretko:2017kvd}, itself an example of a generalized (multipole) symmetry. Energy conservation is what promotes it to linearized gravity.

We check that the dual actions reproduce the hydrodynamic modes, the equilibrium spectra and their sum rules (the static susceptibilities), and detailed balance with the correct linearized free energies.

\paragraph{Towards a higher-form formulation on the Schwinger--Keldysh contour.} These results establish, in the simplest setting, that the fluctuating hydrodynamics of an ordinary dissipative fluid is a higher-form gauge theory. Three extensions lead from here to a complete formulation, and the present construction indicates how each might be carried out. 

The first is dimension. The case $D=2+1$ is special because the dual potentials are an ordinary one-form and a symmetric tensor. The same four steps in $D$ dimensions give a $(D-2)$-form gauge field for diffusion, a Kalb--Ramond two-form in $3+1$ dimensions. For the fluid they give a gauge field with the mixed $[D-2,D-2]$ Young symmetry, which generalizes the Beltrami stress functions of elasticity. The dual of a $3+1$-dimensional fluid is thus a genuinely higher-form, mixed-symmetry gauge theory, and the construction given here is its simplest instance.

The second is global structure. For noncompact fields on contractible patches, the 1-form shift symmetry of the dual is pure gauge. The higher-form symmetry acquires physical content only through nontrivial topology, compactness and flux quantization, and through the defects that carry its charges: vortices, dislocations and their fluid analogues. These are the ingredients of the non-equilibrium charge--vortex duality of ref.~\cite{Tsaloukidis:2025} and of the lattice duality for the compact Kardar--Parisi--Zhang (KPZ) equation~\cite{Sieberer:2016lat}. In the latter, a Villain approximation and Poisson summation turn vortices of a compact phase into integer charges of a dual gauge field. We leave these ingredients out here and compare the two constructions in section~\ref{sec:discussion}.

The third is the Schwinger--Keldysh structure itself. Our dual actions are stochastic, response-integrated actions, not doubled SK theories with a manifest dynamical KMS symmetry. A full higher-form SK formulation of an ordinary fluid, analogous to those of refs.~\cite{Glorioso:2018kcp,Vardhan:2024qdi} for fluids with 1-form symmetry, would require a doubled dual potential. The Lindbladian construction of ref.~\cite{Xu:2026pvd} is a natural microscopic starting point for one. The actions derived here are the classical, linearized limit that any such formulation must reproduce.

The paper is organized as follows. Section~\ref{sec:diffusion} treats diffusion, which serves as a template. Section~\ref{sec:fluid} treats the viscous fluid. Section~\ref{sec:discussion} discusses relations to fracton--elasticity duality, to the non-equilibrium charge--vortex duality of ref.~\cite{Tsaloukidis:2025}, and to compact dualities, and lists open problems. The appendices collect the noise kernel of a two-dimensional fluid, the derivation of the symmetric-tensor parametrization, and the derivation of the linearized action for a viscous fluid in the Landau frame.

\paragraph{Conventions.} Spacetime indices are $\mu,\nu,\ldots\in\{0,1,2\}$ and spatial
indices are $i,j,\ldots\in\{1,2\}=\{x,y\}$. Whenever covariant notation is used, indices
are raised and lowered with the mostly-plus Minkowski metric
$\eta_{\mu\nu}=\mathrm{diag}(-1,+1,+1)$, which should not be confused with the shear
viscosity $\eta$. Repeated spacetime indices, one up and one down, are summed. Spatial indices are raised and lowered with $\delta_{ij}$, so their
position is immaterial, and repeated spatial indices are summed. We fix the Levi-Civita symbol by
$\eps^{012}=+1$, so that $\eps_{012}=-1$. The spatial symbol is
$\eps_{ij}\equiv\eps^{0}{}_{ij}=\eps^{0ij}$, with $\eps_{xy}=\eps^{xy}=+1$; equivalently,
$\eps_{xy}=-\eps_{012}$. We write $\int\dd^3x=\int\dd t\,\dd^2x$. Path integrals are
weighted by $e^{\ii S}$, so a positive Gaussian damping weight appears as a positive
imaginary part of $S$. We use $f(t,\mathbf{x})=\int_{\omega,\vk}e^{-\ii\omega t+\ii\vk\cdot\mathbf{x}}f(\omega,\vk)$, with $\int_{\omega,\vk}\equiv\int\dd\omega\,\dd^2k/(2\pi)^3$, so that $\pa_t\to-\ii\omega$ and $\pa_i\to\ii k_i$. For a real field, $f(-\omega,-\vk)=f(\omega,\vk)^*$.  

\section{Charge diffusion}
\label{sec:diffusion}

\subsection{Schwinger--Keldysh fields and the symmetry breaking pattern}
\label{sec:diff-SK}

Since the rest of the paper relies on it, we first recall how the Schwinger--Keldysh (SK) effective field theory formalism works, using U(1) charge diffusion as a paradigm. This is not meant to be a self-contained review: we only collect the ingredients needed below, and refer to the literature for a complete treatment~\cite{Crossley:2015evo,Glorioso:2018wxw,Chen-Lin:2018kfl,Haehl:2015uoc,Delacretaz:2026owo}. Our emphasis is on the symmetry breaking pattern, which determines the fields we work with.

Real-time correlation functions in a mixed state $\rho_0$ are generated by a path integral over a closed time contour. The contour runs forward in time, evolving the ket of $\rho_0$, and then backward, evolving the bra. Each branch carries its own copy of the fields and its own background gauge field $A_{1\mu}$, $A_{2\mu}$ for the U(1) symmetry,
\begin{equation}
e^{W[A_1,A_2]}=\mathrm{Tr}\Big[U(+\infty,-\infty;A_1)\,\rho_0\,U^\dagger(+\infty,-\infty;A_2)\Big].
\label{eq:SK-W}
\end{equation}
It is convenient to use the average and the difference of the two copies, the $r$- and $a$-type combinations
\begin{equation}
A_{r\mu}=\tfrac12\big(A_{1\mu}+A_{2\mu}\big),\qquad A_{a\mu}=A_{1\mu}-A_{2\mu},
\end{equation}
and similarly for all other fields, including the current operators, $J_r=\tfrac12(J_1+J_2)$ and $J_a=J_1-J_2$. With minimal coupling, the source terms satisfy
\begin{equation}
\int\dd^3x\,\big(A_{1\mu}J_1^\mu-A_{2\mu}J_2^\mu\big)=\int\dd^3x\,\big(A_{a\mu}J_r^\mu+A_{r\mu}J_a^\mu\big).
\label{eq:SK-coupling}
\end{equation}
An $a$-type source therefore couples to an $r$-type current, and vice versa. Derivatives with respect to $A_a$ bring down insertions of $J_r$, e.g.\ $\langle J_r^\mu\rangle=-\ii\,\delta W/\delta A_{a\mu}$, and at $A_a=0$ this is the physical expectation value of the current in the background $A_r$. Derivatives with respect to $A_r$ bring down $J_a$, and mixed correlators such as $\langle J_rJ_a\rangle$ evaluated at $A_a=0$ are the retarded response functions~\cite{Kamenev:2011}. Correlators of $r$-type operators only, such as $\langle J_rJ_r\rangle$, are instead the symmetric (Keldysh) correlators, which encode the fluctuations; these are the objects we compute in sections~\ref{sec:diff-dynamics} and~\ref{sec:fluid-dynamics}. The $r$-fields are therefore the physical variables, and the $a$-fields probe their response and fluctuations.

Unitarity and the trace structure of eq.~\eqref{eq:SK-W} constrain the generating functional~\cite{Crossley:2015evo,Glorioso:2018wxw}. The same constraints apply to the effective action $S[\Phi_r,\Phi_a]$, where $\Phi_r$ and $\Phi_a$ denote collectively the dynamical fields and the external sources in the $r$/$a$ basis. Namely, we have
\begin{equation}
S[\Phi_r,\Phi_a=0]=0,\qquad S^*[\Phi_r,\Phi_a]=-S[\Phi_r,-\Phi_a],\qquad \mathrm{Im}\,S\ge0 .
\label{eq:SK-unitarity}
\end{equation}
By the first condition, every term in $S$ contains at least one $a$-field. By the second, terms with an odd number of $a$-fields have real coefficients, and terms with an even number have imaginary coefficients. Terms linear in the $a$-fields therefore encode the deterministic equations of motion. Terms quadratic in them are imaginary, and by the third condition they give a positive Gaussian weight. We therefore expect them to encode the noise contributions.

\paragraph{Strong and weak symmetry.} Because each branch carries its own conserved current, the U(1) can act on the two branches independently, and the symmetry of the SK path integral is doubled, $\mathrm{U}(1)_1\times\mathrm{U}(1)_2$. Rotations by the same angle on both branches ($r$-type) act on the state as $\rho_0\to U\rho_0U^\dagger$. Rotations by opposite angles ($a$-type) act as $\rho_0\to U\rho_0 U$, i.e.\ on the ket and the bra separately. In the language of open quantum systems, invariance of the dynamics under both is a \emph{strong} symmetry, and invariance only under the diagonal one is a \emph{weak} symmetry~\cite{Buca:2012zz,Albert:2014}. For a system with an exactly conserved charge $Q$ the dynamics has the strong symmetry, but a thermal state does not. The density matrix $\rho_0\propto e^{-\beta(H-\mu_0Q)}$ commutes with $Q$, so it is invariant under $U\rho_0U^\dagger$. However, it is a mixture of different charge sectors, so $U\rho_0\neq e^{\ii\theta}\rho_0$. The thermal state therefore breaks the symmetry spontaneously to its diagonal subgroup~\cite{Akyuz:2023lsm,Lessa:2024gcw,Gu:2024wgc,Huang:2024rml}
\begin{equation}
\mathrm{U}(1)_1\times\mathrm{U}(1)_2\;\longrightarrow\;\mathrm{U}(1)_r .
\label{eq:SWSSB-U1}
\end{equation}
This is the so-called strong-to-weak spontaneous symmetry breaking (SW-SSB)~\cite{Huang:2024rml,Akyuz:2023lsm}.

\paragraph{The fields.} Using the SW-SSB paradigm, the low-energy fields follow from eq.~\eqref{eq:SWSSB-U1} as in any theory of spontaneous symmetry breaking. One introduces a phase field on each branch, $\varphi_1$ and $\varphi_2$, through the invariant combinations
\begin{equation}
B_{s\mu}=A_{s\mu}+\pa_\mu\varphi_s,\qquad s=1,2,
\end{equation}
and the effective action depends on the fields only through $B_{1\mu}$ and $B_{2\mu}$~\cite{Crossley:2015evo,Glorioso:2018wxw}. In the $r$/$a$ basis, $\varphi_a=\varphi_1-\varphi_2$ is the Goldstone mode of the broken $a$-type generator, whereas the diagonal $\mathrm{U}(1)_r$ is unbroken. Therefore, $\varphi_r$ should not be a Goldstone mode. To resolve this apparent paradox, we require invariance of the effective theory under time-independent shifts~\cite{Firat:2025}
\begin{equation}
\varphi_r\to\varphi_r+f(\mathbf{x}).
\label{eq:diag-shift}
\end{equation}
This invariance is what distinguishes a normal diffusive phase from a superfluid, in which $\mathrm{U}(1)_r$ would be broken as well. This parametrization, with two phase fields and the redundancy~\eqref{eq:diag-shift}, is sometimes called the redundant approach~\cite{Firat:2025}.

\paragraph{The classical limit.} 
Local thermal equilibrium is encoded in the dynamical KMS (DKMS) symmetry~\cite{Crossley:2015evo,Glorioso:2017fpd,Sieberer:2015hba}. It is a $\mathbb{Z}_2$ symmetry that combines a microscopic discrete symmetry including time reversal ($\Theta$) with, at finite $\hbar$, a time translation by $\ii\hbar\beta$. Here $\beta$ is the inverse temperature of the initial thermal state. For simplicity, in this paper we take $\Theta$ to be plain time reversal $\mathcal{T}$, which maps $(t,\mathbf{x})\to(-t,\mathbf{x})$ and multiplies each field by its time-reversal parity.

At finite $\hbar$ the DKMS transformation is generically nonlocal in time~\cite{Crossley:2015evo,Glorioso:2017fpd}. However, in the \emph{classical limit} $\hbar\to 0$, the DKMS transformation takes the local form
\begin{equation}
\tilde\varphi_r(t,\mathbf{x})=-\varphi_r(-t,\mathbf{x}),\qquad
\tilde\varphi_a(t,\mathbf{x})=-\varphi_a(-t,\mathbf{x})+\ii\beta\,\partial_t\varphi_r(t,\mathbf{x}),
\label{eq:diff-DKMS-red}
\end{equation}
which is expected to hold exactly~\cite{Glorioso:2018wxw}.\footnote{In our notation, $\partial_t\varphi_r(-t,\mathbf{x})$ is the time derivative of the function $\tilde\varphi_r(t,\mathbf{x})\equiv\varphi_r(-t,\mathbf{x})$. In other words, $\partial_t\varphi_r(-t,\mathbf{x})=-\big(\mathcal{T}(\partial_t\varphi_r)\big)(t,\mathbf{x})$.} Here $\varphi_r$ and $\varphi_a$ are $\mathcal{T}$-odd. This ensures, as we will show in the following, a $\mathcal{T}$-even charge density. Equation~\eqref{eq:diff-DKMS-red} fixes how the classical theory is organized. Indeed, it relates the $a$-type Goldstone to the time derivative of its $r$-type partner. So the two must be counted at the same perturbative order. The classical effective action is thus a joint expansion in derivatives and in $a$-fields, with an $a$-field counted like a derivative. 

In conclusion, the terms appearing in the effective action are fixed by three requirements. The first is symmetries: invariance under constant shifts of $\varphi_a$ and the redundancy eq.~\eqref{eq:diag-shift}. The second is the unitarity conditions~\eqref{eq:SK-unitarity}. The third is DKMS invariance, eq.~\eqref{eq:diff-DKMS-red}.

\subsection{The classical Schwinger--Keldysh action}

Consider a conserved charge at constant temperature $T>0$, with susceptibility $\chi>0$, conductivity $\sigma>0$ and diffusion constant $D=\sigma/\chi$. Taking vanishing sources, the leading-order dissipative action allowed by the requirements above is~\cite{Crossley:2015evo,Glorioso:2018wxw,Huang:2024rml}
\begin{equation}
S[\varphi_r,\varphi_a]=\int\dd^3x\,\Big[\chi\,\mu\,\pa_t\varphi_a-\sigma\,\pa_i\varphi_a\,\pa_i\mu+\ii\,\sigma T\,\pa_i\varphi_a\,\pa_i\varphi_a\Big],\qquad \mu=\pa_t\varphi_r .
\label{eq:diff-S-red}
\end{equation}
The structure anticipated in section~\ref{sec:diff-SK} is explicit. Every term contains the $a$-field $\varphi_a$. The terms linear in $\varphi_a$ are real, and the term quadratic in $\varphi_a$ is imaginary and positive. Varying with respect to $\varphi_a$ at $\varphi_a=0$ gives the diffusion equation for the density $n=\chi\mu$, as we now make explicit.

\paragraph{Matter-field variables.} Because of the redundancy~\eqref{eq:diag-shift}, $\varphi_r$ enters eq.~\eqref{eq:diff-S-red} only through $\mu$. One can therefore trade it for an independent $r$-type matter field, the density $n$, which transforms linearly. Ref.~\cite{Firat:2025} showed that this matter-field approach is equivalent to the redundant one at the level of the path integral, and gave the explicit dictionary between the two. Setting
\begin{equation}
n=\chi\mu,\qquad \psi\equiv-\varphi_a,
\end{equation}
and integrating by parts in time, eq.~\eqref{eq:diff-S-red} becomes
\begin{equation}
S_{\rm GL} = \int\dd^3x\,\Big[\psi\,\pa_t n + D\,\pa_i\psi\,\pa_i n + \ii\,\sigma T(\pa_i\psi)^2\Big].
\label{eq:diff-SGL2}
\end{equation}
A further integration by parts in space gives
\begin{equation}
S_{\rm GL}[n,\psi] = \int\dd^3x\,\Big[\psi\big(\pa_t n - D\nabla^2 n\big) + \ii\,\sigma T\,\pa_i\psi\,\pa_i\psi\Big].
\label{eq:diff-SGL}
\end{equation}
This is the Martin--Siggia--Rose--Janssen--De~Dominicis (MSR) form of the theory~\cite{Martin:1973zz,Janssen:1976,DeDominicis:1976}, with $\psi$ the MSR response field. The term linear in $\psi$ multiplies the diffusion equation. The weight $e^{\ii S_{\rm GL}}$ contains the positive Gaussian factor $\exp[-\sigma T\int(\pa\psi)^2]$. Eq.~\eqref{eq:diff-SGL} is thus the MSR representation of $\pa_t n - D\nabla^2 n + \pa_i\xi_i=0$ with conserved white noise,
\begin{equation}
\langle\xi_i(x)\,\xi_j(y)\rangle = 2\sigma T\,\delta_{ij}\,\delta^{(3)}(x-y).
\label{eq:diff-noise}
\end{equation}
The Goldstone $\psi$ of the broken strong symmetry acts as the Lagrange multiplier of charge conservation, a point we return to in section~\ref{sec:diff-constraint}.

\paragraph{DKMS symmetry in matter-field variables.} In these variables, DKMS reads
\begin{equation}
\tilde n(t,\mathbf{x})=n(-t,\mathbf{x}),\qquad \tilde\psi(t,\mathbf{x})=-\psi(-t,\mathbf{x})+\frac{\ii}{T\chi}\, n(-t,\mathbf{x}).
\label{eq:diff-DKMS}
\end{equation}
Substituting gives
\begin{equation}
S_{\rm GL}[\tilde n,\tilde\psi]=S_{\rm GL}[n,\psi]-\frac{\ii}{T}\int\dd t\,\pa_tF,\qquad F=\int\dd^2x\,\frac{n^2}{2\chi},
\label{eq:diff-DKMS-var}
\end{equation}
where, on the right-hand side, the time integration variable has been relabelled $t\to-t$. The action is thus invariant up to a boundary term, given by the change in the quadratic free energy. Note that cancellation of the bulk terms requires the noise coefficient in eq.~\eqref{eq:diff-SGL} to be $\sigma T$, with $\sigma=\chi D$. Thus DKMS fixes the noise strength in terms of the conductivity.
In the MSR formulation of equilibrium Langevin dynamics, the
fluctuation--dissipation relation also follows from a supersymmetric
Ward identity~\cite{Surowka:2017epz}.

\subsection{First-order form}

Introduce an unconstrained real spatial current $j_i$ and consider
\begin{equation}
S_P[n,j,\psi] = \int\dd^3x\,\Big[\psi\big(\pa_t n + \pa_i j_i\big) + \frac{\ii}{4\sigma T}\big(j_i + D\pa_i n\big)^2\Big].
\label{eq:diff-SP}
\end{equation}
To see that it is equivalent to eq.~\eqref{eq:diff-SGL2}, integrate the $\psi\,\pa_i j_i$ term by parts and set $q_i=j_i+D\pa_i n$. The exponent becomes
\begin{align}
\ii S_P &= \ii\!\int\!\dd^3x\,\psi\,\pa_t n - \int\dd^3x\,\Big[\frac{q_iq_i}{4\sigma T} + \ii q_i\pa_i\psi - \ii D\,\pa_i n\,\pa_i\psi\Big] \nonumber\\
&= \ii\!\int\!\dd^3x\,\big[\psi\,\pa_t n + D\,\pa_i n\,\pa_i\psi\big] - \int\dd^3x\,\Big[\frac{(q_i + 2\ii\sigma T\pa_i\psi)^2}{4\sigma T} + \sigma T(\pa_i\psi)^2\Big].
\end{align}
The integral over $q_i + 2\ii\sigma T\pa_i\psi$ is an ordinary Gaussian at each spacetime point. Indeed, consider the change of integration variables
\begin{equation}
(n,\psi,j_i)\;\to\;(n,\psi,j_i'),\qquad j_i' = j_i + D\pa_i n + 2\ii\sigma T\pa_i\psi .
\end{equation}
It leaves $n$ and $\psi$ untouched and shifts $j_i$ by a combination of the other fields. Its Jacobian matrix is therefore block-triangular with identity blocks on the diagonal, and the Jacobian is unity. The shift is complex, so it moves the $j_i$ contour off the real axis at each spacetime point. Since the integrand is entire and the Gaussian $e^{-j'_ij'_i/4\sigma T}$ decays, Cauchy's theorem allows us to move the contour back to the real axis. We then obtain
\begin{equation}
\int\cD j\; e^{\ii S_P[n,j,\psi]} = \N\, e^{\ii S_{\rm GL}[n,\psi]},
\label{eq:diff-HS}
\end{equation}
where $\N$ is a field-independent constant.

The first-order action inherits the DKMS symmetry. Supplementing eq.~\eqref{eq:diff-DKMS} with
\begin{equation}
\tilde j_i(t,\mathbf{x})=-j_i(-t,\mathbf{x}),
\label{eq:diff-DKMS-j}
\end{equation}
the current $J^\mu=(n,j_i)$ transforms as a $\mathcal T$-even density and a $\mathcal T$-odd flux. Then $\pa_t\tilde n+\pa_i\tilde j_i=-(\pa_tn+\pa_ij_i)(-t,\mathbf{x})$, so the continuity equation is mapped to itself. Provided $\sigma=\chi D$, the bulk terms cancel as before and
\begin{equation}
S_P[\tilde n,\tilde j,\tilde\psi]=S_P[n,j,\psi]-\frac{\ii}{T}\int\dd t\,\pa_tF.
\label{eq:diff-DKMS-SP}
\end{equation}
So the action is invariant up to the same boundary term as in eq.~\eqref{eq:diff-DKMS-var}. The Hubbard--Stratonovich step therefore commutes with DKMS.
\subsection{Conservation as a constraint}
\label{sec:diff-constraint}

Collect the fluctuating current into $J^\mu=(n,j_x,j_y)$. In eq.~\eqref{eq:diff-SP} the response field appears only linearly, multiplying $\pa_\mu J^\mu$. Its integral is therefore a delta functional:
\begin{equation}
Z = \int\cD n\,\cD j\,\cD\psi\; e^{\ii S_P}
= \N\int\cD n\,\cD j\;\delta\big[\pa_t n + \pa_i j_i\big]\,
\exp\Big[-\frac{1}{4\sigma T}\int\dd^3x\,\big(j_i+D\pa_i n\big)^2\Big].
\label{eq:diff-Z-delta}
\end{equation}
To see this explicitly, discretize spacetime into cells $a$ of volume $v$. For $F=\pa_\mu J^\mu$,
\begin{equation}
\int\cD\psi\; e^{\ii\int\psi F} \;\propto\; \prod_a\int_{-\infty}^{\infty}\dd\psi_a\,e^{\ii v\psi_a F_a}
= \prod_a\frac{2\pi}{v}\,\delta(F_a) \;\propto\; \delta[F].
\end{equation}
Charge conservation therefore holds exactly on every configuration that contributes to $Z$, and not only on the saddle point.

In the language of eq.~\eqref{eq:SWSSB-U1}, the Lagrange multiplier $\psi$ is the Goldstone mode of the broken strong symmetry, and the delta functional in eq.~\eqref{eq:diff-Z-delta} is the Ward identity of that symmetry, imposed on every configuration. This is why the object dualized below is the physical current $J^\mu$, whose conservation follows from the strong symmetry. A weak symmetry alone would imply only the conservation of a response current, as in ref.~\cite{Sieberer:2016lat} (see section~\ref{sec:discussion}). The dual gauge field introduced next solves this Ward identity identically.

\subsection{The dual gauge field}

On a contractible patch, every divergence-free $J^\mu$ can be written as
\begin{equation}
J^\mu = \frac{1}{2\pi}\,\eps^{\mu\nu\rho}\pa_\nu b_\rho\equiv\frac{1}{4\pi}\,\eps^{\mu\nu\rho}\mathcal F_{\nu\rho},
\label{eq:J-from-b}
\end{equation}
with gauge redundancy $b_\mu\to b_\mu+\pa_\mu\Lambda$. 
Define the dual electric and magnetic fields
\begin{equation}
B = \mathcal F_{xy},\qquad E_i = \mathcal F_{ti} .
\end{equation}
Equation~\eqref{eq:J-from-b} then states
\begin{equation}
n = \frac{B}{2\pi},\qquad j_i = -\frac{1}{2\pi}\,\eps_{ij}E_j
\quad\big(j_x=-E_y/2\pi,\ j_y=E_x/2\pi\big),
\label{eq:diff-dictionary}
\end{equation}
and continuity becomes the Bianchi identity
\begin{equation}
\pa_t B - \eps_{ij}\pa_i E_j = 0 .
\label{eq:diff-Bianchi}
\end{equation}
Locally, the constrained measure in eq.~\eqref{eq:diff-Z-delta} becomes $\cD b_\mu/\text{gauge}$. The number of independent functions in the two measures agrees: three components of $b_\mu$ minus one gauge function $\Lambda$ leave two, matching three components of $J^\mu$ minus one constraint. This is a statement about the integration measure, not a count of propagating modes. Equation~\eqref{eq:diff-Z-delta} can therefore be rewritten as a path integral over the gauge field $b_\mu$. Its action, derived next, defines the dual theory.

\subsection{The dual stochastic action}

Substituting eq.~\eqref{eq:diff-dictionary} into the current weight gives $j_i+D\pa_i n = \frac{1}{2\pi}\big(-\eps_{ij}E_j + D\pa_i B\big)$. Hence
\begin{equation}
Z_{\rm dual} = \int\frac{\cD b_\mu}{\text{gauge}}\;
\exp\Big[-\frac{1}{16\pi^2\sigma T}\int\dd^3x\,\big(\eps_{ij}E_j - D\pa_i B\big)^2\Big],
\end{equation}
or, in the convention $Z=\int\cD b\,e^{\ii S}$,
\begin{equation}
\;S_{\rm dual}[b] = \frac{\ii}{16\pi^2\sigma T}\int\dd^3x\,\Big[\eps_{ij}\big(\pa_t b_j - \pa_j b_0\big) - D\,\pa_i\big(\pa_x b_y - \pa_y b_x\big)\Big]^2.\;
\label{eq:diff-Sdual}
\end{equation}
The action is local and manifestly gauge invariant. There is no Maxwell term and no Chern--Simons term: the only weight is dissipative.

The DKMS symmetry survives the duality. Recalling eqs.~\eqref{eq:diff-DKMS} and~\eqref{eq:diff-DKMS-j}, the dictionary~\eqref{eq:diff-dictionary} gives
\begin{equation}
\tilde b_i(t,\mathbf{x})=b_i(-t,\mathbf{x}),\qquad
\tilde b_0(t,\mathbf{x})=-b_0(-t,\mathbf{x}),
\end{equation}
so $b_0$ is time-reversal odd and $b_i$ is time-reversal even. The dual action then transforms as
\begin{equation}
S_{\rm dual}[\tilde b] - S_{\rm dual}[b] = -\frac{\ii}{T}\int\dd t\,\pa_t F,\qquad
F = \int\dd^2x\,\frac{n^2}{2\chi},
\label{eq:diff-KMS}
\end{equation}
with the same boundary term as in the original theory. Eq. \eqref{eq:diff-KMS} is detailed balance for the dual weight. Once external sources are introduced consistently with the DKMS symmetry, it implies the classical fluctuation–dissipation theorem~\cite{Glorioso:2018wxw,Agarwal:1972,Aron:2010,Sieberer:2015hba}.

\subsection{Higher-form symmetries}\label{sec:higher-form-diff}
Since $S_{\rm dual}$ depends on $b_\mu$ only through $J^\mu[b]$, the dual has the two
symmetries familiar from Maxwell theory in $2+1$ dimensions.
The \emph{magnetic} $0$-form symmetry has current $J^\mu[b]=\frac{1}{4\pi}\eps^{\mu\nu\rho}\mathcal F_{\nu\rho}$,
conserved off shell by the Bianchi identity~\eqref{eq:diff-Bianchi}; it is the original $\mathrm{U}(1)_a$, whose Ward identity is the conservation of the physical current.
The \emph{electric} $1$-form symmetry acts as $b_\mu\to b_\mu+\lambda_\mu$ with $\dd\lambda=0$.
Defining the conjugate $\vartheta_\mu\equiv\delta S_{\rm dual}/\delta J^\mu$, a variation with arbitrary $\lambda_\mu$ gives
\begin{equation}
\delta S_{\rm dual}=-\int\dd^3x\,\lambda_\beta\,\pa_\alpha\mathcal J^{\alpha\beta},
\qquad \mathcal J^{\alpha\beta}=\frac{1}{2\pi}\eps^{\alpha\beta\mu}\vartheta_\mu ,
\end{equation}
with
\begin{equation}\label{eq:vartheta}
\vartheta_i=-\frac{\ii}{4\pi\sigma T}\big(\eps_{ij}E_j-D\,\pa_iB\big),\qquad \vartheta_0=-D\,\pa_k\vartheta_k ,
\end{equation}
so $\mathcal J^{\alpha\beta}$ is the electric $2$-form current, and its conservation,
$\eps^{\mu\nu\rho}\pa_\nu\vartheta_\rho=0$, is the equation of motion of $b_\mu$.
As in electrodynamics, the electric current is the variation of the action with respect
to the field strength. What differs is the constitutive relation: in Maxwell theory
$\vartheta\propto\star\mathcal F$, so the two currents are Hodge dual, whereas here $\vartheta$ is
fixed by eq.~\eqref{eq:vartheta}.
The content of $\vartheta$ becomes transparent in the parent action~\eqref{eq:diff-SP}: the
Schwinger--Dyson equation of the Gaussian $j_i$-integral identifies
\begin{equation}
\vartheta_\mu\;\longleftrightarrow\;\pa_\mu\psi ,
\end{equation}
up to contact terms. The equation of motion $\dd\vartheta=0$ thus says that $\vartheta$ is
locally exact, with the response field as its potential, and the electric current is the
winding current $\frac{1}{2\pi}\star\dd\psi$ of the Goldstone of the broken $a$-type $\mathrm{U}(1)$.
This is the usual dictionary of $2+1$-dimensional particle--vortex duality
(electric $1$-form symmetry $\leftrightarrow$ winding symmetry of the dual scalar), with
$\psi$ in the role of the dual scalar. The charged objects are Wilson lines,
$\oint_{\pa\Sigma}b=2\pi\int_\Sigma\star J$, i.e.\ open-surface magnetic symmetry
operators, which in Schwinger--Keldysh language are insertions of an $a$-type source
counting the charge transported through $\Sigma$. For noncompact $\psi$ on contractible
patches all electric charges $\oint_\gamma\vartheta$ vanish; they become nontrivial only if
$\psi$ can wind, which is the compact situation discussed in section~\ref{sec:discussion}.

\subsection{Dynamics and spectra}
\label{sec:diff-dynamics}

We work in Fourier space. Since the response fields have been integrated out, all two-point functions computed below are \emph{symmetric correlators},
\begin{equation}
G^S_{AB}(\omega,\vk)=\int\dd t\,\dd^2x\;e^{\ii\omega t-\ii\vk\cdot\mathbf{x}}\;\tfrac12\big\langle\{A(t,\mathbf{x}),B(0,\mathbf{0})\}\big\rangle ,
\end{equation}
i.e.\ the $rr$ (Keldysh) correlators of the SK theory~\cite{Glorioso:2018wxw,Kamenev:2011}. Retarded functions are not obtained by inverting the kernel; they follow from the response to external sources. Since we do not couple our theories to external sources, we do not compute response functions here.\footnote{For linear response functions in hydrodynamics, see e.g.\ refs.~\cite{Kadanoff:1963,Kovtun:2012rj}.}

By rotational invariance we take $\vk=k\,\hat{\mathbf{x}}$, and we work in the Coulomb gauge $\pa_ib_i=0$, i.e.\ $b_x=0$. The remaining components are $b_0$ and $b_y$, with
\begin{equation}
\begin{gathered}
B=\ii k\,b_y,\qquad E_x=-\ii k\,b_0,\qquad E_y=-\ii\omega\,b_y,\\
n=\frac{\ii k}{2\pi}\,b_y,\qquad j_x=\frac{\ii\omega}{2\pi}\,b_y,\qquad j_y=-\frac{\ii k}{2\pi}\,b_0 ,
\end{gathered}
\label{eq:diff-coulomb-fields}
\end{equation}
by eq.~\eqref{eq:diff-dictionary}. The component $b_y$ thus carries the charge and the longitudinal current, while the scalar potential $b_0$ carries the transverse current. In Fourier space eq.~\eqref{eq:diff-Sdual} becomes
\begin{equation}
S_{\rm dual} = \frac{\ii}{16\pi^2\sigma T}\int_{\omega,\vk}\Big[k^2\,|b_0(\omega,\vk)|^2+\big(\omega^2+D^2k^4\big)\,|b_y(\omega,\vk)|^2\Big].
\label{eq:diff-Sfourier}
\end{equation}
We write $e^{\ii S_{\rm dual}}=\exp\big[-\tfrac12\int_{\omega,\vk}\mathbf{b}^\dagger\mathbf{K}\,\mathbf{b}\big]$ with $\mathbf{b}=(b_0,b_y)^T$. Then
\begin{equation}
\mathbf{K}=\frac{1}{8\pi^2\sigma T}
\begin{pmatrix} k^2 & 0\\ 0 & \omega^2+D^2k^4\end{pmatrix},
\qquad
\det\mathbf{K}=\frac{k^2\big(\omega^2+D^2k^4\big)}{(8\pi^2\sigma T)^2}.
\label{eq:diff-K}
\end{equation}
Both entries are real and non-negative, so $e^{\ii S_{\rm dual}}$ is a convergent Gaussian weight. The matrix is diagonal, so the two sectors decouple. The zeros of $\det\mathbf{K}$ in the complex $\omega$ plane are $\omega=\pm\ii Dk^2$, while the $b_0$ sector contributes the factor $k^2$, which does not depend on $\omega$. Inverting $\mathbf{K}$, $\langle \mathrm{b}_a(\omega,\vk)\,\mathrm{b}_b(-\omega,-\vk)\rangle=(\mathbf{K}^{-1})_{ab}$, gives the symmetric correlators 
\begin{equation}
\langle b_0\,b_0\rangle=\frac{8\pi^2\sigma T}{k^2},\qquad
\langle b_y\,b_y\rangle=\frac{8\pi^2\sigma T}{\omega^2+D^2k^4},\qquad
\langle b_0\,b_y\rangle=0 .
\label{eq:diff-prop}
\end{equation}

\paragraph{Density sector.} By eqs.~\eqref{eq:diff-coulomb-fields} and~\eqref{eq:diff-prop}, the density spectrum is
\begin{equation}
\langle n(\omega,\vk)\,n(-\omega,-\vk)\rangle=\frac{k^2}{4\pi^2}\,\langle b_y\,b_y\rangle = \frac{2\sigma T k^2}{\omega^2+D^2k^4}.
\label{eq:diff-spectrum}
\end{equation}
Since $|b_y|^2=4\pi^2|n|^2/k^2$, the $b_y$ term of eq.~\eqref{eq:diff-Sfourier} can equivalently be written as $\frac{\ii}{4\sigma T}\int_{\omega,\vk}|(-\ii\omega+Dk^2)\,n|^2/k^2$. This is the Onsager--Machlup weight of the stochastic diffusion equation $(-\ii\omega+Dk^2)\,n=-\ii k_i\xi_i$ with the noise~\eqref{eq:diff-noise}. The poles of eq.~\eqref{eq:diff-spectrum} sit at the zeros of $\det\mathbf{K}$, $\omega=\pm\ii Dk^2$. The one in the lower half plane, $\omega=-\ii Dk^2$, is the diffusive mode. Integration over $\omega/2\pi$ gives $\sigma T/D=\chi T$, the classical equal-time fluctuation fixed by the susceptibility.

\paragraph{Current correlations.} The symmetric correlator of $b_0$ does not depend on $\omega$, so it is instantaneous in time and has no pole. By eq.~\eqref{eq:diff-coulomb-fields},
\begin{equation*}
\langle j_y\,j_y\rangle=\frac{k^2}{4\pi^2}\,\langle b_0\,b_0\rangle=2\sigma T,\qquad
\langle j_x\,j_x\rangle=\frac{\omega^2}{4\pi^2}\,\langle b_y\,b_y\rangle=\frac{2\sigma T\,\omega^2}{\omega^2+D^2k^4},\qquad
\langle j_x\,j_y\rangle=0 .
\end{equation*}
Since $j_x$ and $j_y$ are the components of $\mathbf{j}$ along and transverse to $\vk$, restoring rotational invariance gives the full current correlator \cite{Landau:1957}
\begin{equation}
\langle j_i(\omega,\vk)\,j_l(-\omega,-\vk)\rangle = 2\sigma T\Big(\delta_{il}-\frac{k_ik_l}{k^2}\Big) + \frac{k_ik_l}{k^2}\,\frac{2\sigma T\,\omega^2}{\omega^2+D^2k^4}.
\label{eq:diff-jj}
\end{equation}
The longitudinal part equals $(\omega^2/k^2)\langle nn\rangle$, as required by continuity, and carries the diffusive pole. The transverse part has no pole. It is the transverse projection of the white noise~\eqref{eq:diff-noise}, i.e.\ transverse current noise, which carries no charge and does not enter the density dynamics. The viscous fluid has a counterpart of $b_0$ that does not decouple (section~\ref{sec:fluid-dynamics}).

\section{Viscous hydrodynamics}
\label{sec:fluid}

\subsection{The classical Schwinger--Keldysh fluid}
\label{sec:fluid-SK}

We linearize about a relativistic fluid at rest with temperature $T_0>0$, enthalpy density $w=\varepsilon_0+p_0>0$, speed of sound $c_s$, shear viscosity $\eta>0$ and bulk viscosity $\zeta>0$. There is no conserved charge besides energy and momentum.

\paragraph{Symmetry breaking pattern.} The symmetry acting on the SK contour is now two copies of the Poincar\'e group. A thermal state at rest is invariant only under diagonal translations and rotations, so the pattern~\cite{Akyuz:2023lsm,Landry:2019iel} is
\begin{equation}
\mathrm{ISO}(2,1)_1\times\mathrm{ISO}(2,1)_2\;\longrightarrow\;\big(\mathrm{SO}(2)\ltimes\mathbb{R}^{2,1}\big)_r .
\label{eq:SWSSB-fluid}
\end{equation}
As in any strong-to-weak breaking, all $a$-type generators are broken. In addition, the diagonal boosts are broken by the rest frame of the fluid. The broken $a$-type translations give the Goldstone fields $X_a^\mu$. Their KMS partners, the $r$-type embedding fields $X_r^\mu$, define the fluid worldvolume~\cite{Glorioso:2018wxw}. In the classical limit and in the physical-spacetime formulation, however, the embedding fields enter only through the local energy-density fluctuation $e$ and the velocity $v_i$. The $a$-translation Goldstones, on the other hand, enter through their pull-back $\hat X_a^\mu(x)$ to physical spacetime, which in the rest of the paper we trade for the response fields $\psi_\nu=-\hat X_{a\nu}$ (see appendix~\ref{app:linear} for further details). The remaining Goldstone modes are removed by inverse-Higgs constraints~\cite{Landry:2019iel}. The time-independent relabelings of the fluid worldvolume~\cite{Crossley:2015evo} play the role that the time-independent shifts of $\varphi_r$ play for diffusion: they select the normal phase, which here means a fluid rather than a solid, whereas for diffusion it meant normal diffusion rather than superfluid behaviour.

\paragraph{The classical action in the Landau frame.} As anticipated, the physical fields are the local energy-density fluctuation $e$ and the momentum density $g_i=wv_i$, and the response fields are $\psi_0$ and $\psi_i$. We use the Landau frame, in which $T^{00}=e$ and $T^{0i}=g_i$ receive no derivative corrections. Appendix~\ref{app:linear} gives the details of the derivation below. For covenience, we define  the traceless symmetric gradient of a vector field $V_i$ 
\begin{equation}
S_{ij}[V] = \pa_i V_j + \pa_j V_i - \delta_{ij}\,\pa_k V_k,
\label{eq:Sij}
\end{equation}
and the constitutive stress as
\begin{equation}
\Pc_{ij}[e,g] = c_s^2\,e\,\delta_{ij} - \frac{\eta}{w}\,S_{ij}[g] - \frac{\zeta}{w}\,\delta_{ij}\,\pa_k g_k .
\label{eq:Pic}
\end{equation}
With vanishing sources, the leading-order quadratic action for a viscous fluid is
\begin{equation}
S_{\rm GL}[e,g,\psi] = \int\dd^3x\,\Big[\psi_0\big(\pa_t e+\pa_i g_i\big) + \psi_i\big(\pa_t g_i + \pa_j\Pc_{ij}\big)
+ \ii T_0\Big(\frac{\eta}{2}\,S_{ij}[\psi]S_{ij}[\psi] + \zeta\,(\pa_k\psi_k)^2\Big)\Big].
\label{eq:fluid-SGL}
\end{equation}
Eq.~\eqref{eq:fluid-SGL} is the Landau-frame representative of the general quadratic action at leading dissipative order of refs.~\cite{Crossley:2015evo,Glorioso:2017fpd}.

Noise enters only the momentum equations, as the divergence of a symmetric stress noise with
\begin{equation}
\langle\xi_{ij}(x)\,\xi_{kl}(y)\rangle = 2T_0\Big[\eta\big(\delta_{ik}\delta_{jl}+\delta_{il}\delta_{jk}-\delta_{ij}\delta_{kl}\big) + \zeta\,\delta_{ij}\delta_{kl}\Big]\,\delta^{(3)}(x-y).
\label{eq:fluid-noise}
\end{equation}
Indeed, averaging $\exp(-\ii\int\pa_j\psi_i\,\xi_{ij})$ over eq.~\eqref{eq:fluid-noise} produces
\begin{equation}
\exp\Big\{-T_0\int\dd^3x\,\Big[\frac{\eta}{2}\,S[\psi]\!\cdot\!S[\psi]+\zeta(\pa_k\psi_k)^2\Big]\Big\},
\qquad \tfrac12 S[\psi]\,\cdot\,S[\psi] = \pa_j\psi_i\pa_j\psi_i + \pa_j\psi_i\pa_i\psi_j - (\pa_k\psi_k)^2 .
\end{equation}
This is exactly the Gaussian damping factor that the imaginary (noise) term of eq.~\eqref{eq:fluid-SGL} contributes to the weight $e^{\ii S_{\rm GL}}$. Integrating the stress term by parts and using $\pa_j\psi_i\,S_{ij}[g]=\tfrac12 S_{ij}[\psi]S_{ij}[g]$ gives
\begin{equation}
\begin{aligned}
S_{\rm GL} = \int\dd^3x\,\Big[&\psi_0(\pa_t e+\pa_i g_i) + \psi_i(\pa_t g_i + c_s^2\pa_i e) + \frac{\eta}{2w}\,S[\psi]\!\cdot\!S[g] + \frac{\zeta}{w}\,(\pa_k\psi_k)(\pa_l g_l)\\
&+ \ii T_0\Big(\frac{\eta}{2}\,S[\psi]\!\cdot\!S[\psi]+\zeta(\pa_k\psi_k)^2\Big)\Big].
\end{aligned}
\label{eq:fluid-SGL-expanded}
\end{equation}

\paragraph{DKMS symmetry.} As in section 2, we take $\Theta=\mathcal T$. The energy density $e$ is $\mathcal{T}$-even and the momentum density $g_i$ is $\mathcal{T}$-odd (see appendix \ref{app:linear} for further details). Denote by
\begin{equation}
f=\frac{g_ig_i}{2w}+\frac{c_s^2e^2}{2w},\qquad
\mu_e\equiv\frac{\pa f}{\pa e}=\frac{c_s^2e}{w},\qquad
\frac{\pa f}{\pa g_i}=\frac{g_i}{w}=v_i,
\label{eq:fluid-free-energy}
\end{equation}
the linearized free-energy density and its conjugates. The classical DKMS transformation is
\begin{equation}
\begin{aligned}
\tilde e(t,\mathbf{x})&=e(-t,\mathbf{x}), &
\tilde g_i(t,\mathbf{x})&=-g_i(-t,\mathbf{x}),\\
\tilde\psi_0(t,\mathbf{x})&=-\psi_0(-t,\mathbf{x})+\ii\beta_0\,\mu_e(-t,\mathbf{x}), &
\tilde\psi_i(t,\mathbf{x})&=\psi_i(-t,\mathbf{x})-\ii\beta_0\,v_i(-t,\mathbf{x}),
\end{aligned}
\label{eq:fluid-DKMS}
\end{equation}
with $\beta_0=1/T_0$. Under it,
\begin{equation}
S_{\rm GL}[\tilde e,\tilde g,\tilde\psi]=S_{\rm GL}[e,g,\psi]-\ii\beta_0\int\dd t\,\pa_tF,\qquad F=\int\dd^2x\,f .
\label{eq:fluid-DKMS-var}
\end{equation}
As for diffusion, invariance fixes the noise in terms of the dissipative coefficients, which yields the action in the form~\eqref{eq:fluid-SGL}. Appendix~\ref{app:linear} derives the full set of DKMS constraints for the general-frame fields.

\subsection{First-order form for the stress}

Introduce an unconstrained real symmetric spatial stress $\Pi_{ij}=\Pi_{ji}$ (three components). We introduce only the spatial block. In the Landau frame the components
$T^{00}=e$ and $T^{0i}=g_i$ receive no dissipative corrections, and therefore
no noise: the noise, like the dissipation, enters only through the spatial
stress \cite{Kovtun:2012rj}. The densities $e$ and $g_i$ still fluctuate, but only because they
respond to the stress noise through the conservation laws. Restricting to the
spatial block also means that the singular (zero-eigenvalue) directions of the
full spacetime noise kernel, which vanishes in the $T^{0\nu}$ directions, never
appear. Define the deviation from the constitutive relation and its traceless part,
\begin{equation}
q_{ij} = \Pi_{ij} - \Pc_{ij}[e,g],\qquad q^T_{ij} = q_{ij} - \tfrac12\delta_{ij}q_{kk},
\end{equation}
and the first-order action
\begin{equation}
S_P[e,g,\Pi,\psi] = \int\dd^3x\,\Big[\psi_0(\pa_t e+\pa_i g_i) + \psi_i(\pa_t g_i+\pa_j\Pi_{ij})
+ \frac{\ii}{8T_0\eta}\,q^T_{ij}q^T_{ij} + \frac{\ii}{16T_0\zeta}\,(q_{kk})^2\Big].
\label{eq:fluid-SP}
\end{equation}
Appendix~\ref{app:noise} shows that the two Gaussian coefficients are precisely the inverse of the noise kernel eq.~\eqref{eq:fluid-noise}, channel by channel. To show $S_P\simeq S_{\rm GL}$, integrate $\psi_i\pa_j\Pi_{ij}$ by parts and split $\Pi=\Pc+q$:
\begin{equation}
-\pa_j\psi_i\,\Pi_{ij} = -\pa_j\psi_i\,\Pc_{ij} - \tfrac12 S_{ij}[\psi]\,q^T_{ij} - \tfrac12(\pa_k\psi_k)\,q_{kk}.
\end{equation}
The first term reproduces the deterministic part of eq.~\eqref{eq:fluid-SGL-expanded}. In the exponent the $q$-dependent terms complete the square separately in the traceless and trace channels:
\begin{align}
-\frac{q^Tq^T}{8T_0\eta} - \frac{\ii}{2}\,S[\psi]\!\cdot\!q^T &= -\frac{\big(q^T+2\ii T_0\eta\,S[\psi]\big)^2}{8T_0\eta} - \frac{T_0\eta}{2}\,S[\psi]\!\cdot\!S[\psi], \label{eq:HS-traceless}\\
-\frac{(q_{kk})^2}{16T_0\zeta} - \frac{\ii}{2}\,(\pa_k\psi_k)\,q_{kk} &= -\frac{\big(q_{kk}+4\ii T_0\zeta\,\pa_k\psi_k\big)^2}{16T_0\zeta} - T_0\zeta\,(\pa_k\psi_k)^2 . \label{eq:HS-trace}
\end{align}
Since $\Pi\to q$ has unit Jacobian, the pointwise Gaussian integral gives
\begin{equation}
\int\cD\Pi\; e^{\ii S_P[e,g,\Pi,\psi]} = \N\,e^{\ii S_{\rm GL}[e,g,\psi]},
\end{equation}
which confirms the signs and both noise coefficients.

\subsection{Conservation as a constraint}

Assemble the fluctuating stress tensor
\begin{equation}
T^{00}=e,\qquad T^{0i}=T^{i0}=g^i,\qquad T^{ij}=\Pi^{ij}.
\label{eq:Tmunu}
\end{equation}
It is symmetric by construction: $g$ is both the energy flux and the momentum density, and $\Pi$ is symmetric. In eq.~\eqref{eq:fluid-SP} the response fields appear linearly, multiplying $\pa_\mu T^{\mu\nu}$. Exactly as in eq.~\eqref{eq:diff-Z-delta},
\begin{equation}
Z = \N\int\cD e\,\cD g\,\cD\Pi\;\prod_{\nu=0}^{2}\delta\big[\pa_\mu T^{\mu\nu}\big]\;
\exp\Big[-\int\dd^3x\,\Big(\frac{q^T_{ij}q^T_{ij}}{8T_0\eta} + \frac{(q_{kk})^2}{16T_0\zeta}\Big)\Big].
\label{eq:fluid-Z-delta}
\end{equation}
There are six integration variables ($e$, $g_i$, $\Pi_{ij}$), subject to three local constraints.

\subsection{Symmetric dual potential}

On a contractible patch, a conserved \emph{symmetric} tensor admits the representation
\begin{equation}
T^{\mu\nu}[h] = \eps^{\mu\alpha\beta}\,\eps^{\nu\gamma\delta}\,\pa_\alpha\pa_\gamma\,h_{\beta\delta},\qquad h_{\beta\delta}=h_{\delta\beta}.
\label{eq:T-from-h}
\end{equation}
This is the linearized Einstein tensor of $h_{\mu\nu}$, up to normalization, and it is the spacetime version of the Beltrami stress-function representation of elasticity~\cite{Kleinert:1989}. It follows from two applications of the Poincar\'e lemma (appendix~\ref{app:poincare}). First, $\pa_\mu T^{\mu\nu}=0$ for each $\nu$ gives $T^{\mu\nu}=\eps^{\mu\alpha\beta}\pa_\alpha b_\beta{}^\nu$. Second, symmetry of $T$ is equivalent to the further conservation law $\pa_\nu\big(b_\lambda{}^\nu-\delta_\lambda^\nu b\big)=0$, with $b=b_\nu{}^\nu$, which is solved by a symmetric $h$.  Equation~\eqref{eq:T-from-h} is invariant under linearized diffeomorphisms,
\begin{equation}
h_{\mu\nu}\to h_{\mu\nu}+\pa_\mu\xi_\nu+\pa_\nu\xi_\mu .
\label{eq:diffeo}
\end{equation}

Define
\begin{equation}
\begin{gathered}
\cA_{ij} = \pa_t h_{ij} - \pa_i h_{0j} - \pa_j h_{0i},\qquad
\cE_{ij} = \pa_t \cA_{ij} + \pa_i\pa_j h_{00},\\
\cB^0 = \eps_{ab}\eps_{cd}\,\pa_a\pa_c h_{bd} = \nabla^2 h_{kk} - \pa_a\pa_b h_{ab},\qquad
\cB_i = -\eps_{ij}\eps_{ab}\,\pa_a\cA_{bj} = \pa_j \cA_{ij} - \pa_i \cA_{kk}.
\end{gathered}
\label{eq:AER}
\end{equation}
We call $\cB^\nu=(\cB^0,\cB^i)$ and $\cE_{ij}$ the magnetic and electric fields of $h_{\mu\nu}$. For each $\nu$, $\cB^\nu$ is the magnetic field $\eps^{0ab}\pa_a b_b{}^\nu$ of the dual one-form $b_\beta{}^\nu$, just as $n=B/2\pi$ is the magnetic field of $b_\mu$ in the diffusion dual. Under eq.~\eqref{eq:diffeo}, $\delta \cA_{ij}=-2\pa_i\pa_j\xi_0$ and $\delta h_{00}=2\pa_t\xi_0$. The spatial $\xi_i$ drop out of $\cA_{ij}$, and $\cE_{ij}$, $\cB^0$ and $\cB_i$ are gauge invariant. Explicitly, $\cE_{ij}=\ddot h_{ij}-\pa_t(\pa_i h_{0j}+\pa_j h_{0i})+\pa_i\pa_j h_{00}$. Evaluating eq.~\eqref{eq:T-from-h} component by component gives the dictionary
\begin{equation}
e = \cB^0,\qquad g_i = \cB_i,\qquad \Pi_{ij} = \eps_{ia}\eps_{jc}\cE_{ac} = \delta_{ij}\cE_{kk} - \cE_{ij}.
\label{eq:fluid-dictionary}
\end{equation}
Since $\cB_0$ is the linearized scalar curvature of the spatial metric perturbation $h_{ij}$, so is the energy density. The conservation laws become Bianchi identities:
\begin{equation}
\pa_t \cB^0 + \pa_i \cB_i = 0,\qquad \pa_t \cB_j + \pa_j\cE_{kk} - \pa_i\cE_{ij} = 0 .
\label{eq:fluid-Bianchi}
\end{equation}
Both can be verified directly from eq.~\eqref{eq:AER}.

Locally, the constrained measure of eq.~\eqref{eq:fluid-Z-delta} becomes $\cD h_{\mu\nu}/\mathrm{Diff}$. The count works: six components of $h_{\mu\nu}$ minus three gauge functions leaves three, which matches six components of $(e,g_i,\Pi_{ij})$ minus three constraints.

\subsection{The dual stochastic action}

Using eq.~\eqref{eq:fluid-dictionary} and $\pa_k \cB_k=-\pa_t \cB^0$, one finds $\Pi_{kk}=\cE_{kk}$ and $\Pi^T_{ij}=-\cE^T_{ij}$, where $\cE^T$ is the traceless part of $\cE$. Therefore
\begin{equation}
q^T_{ij} = -\cE^T_{ij} + D\,S_{ij}[\cB],\qquad
q_{kk} = \cE_{kk} - 2c_s^2 \cB^0 - \frac{2\zeta}{w}\,\pa_t \cB^0,
\end{equation}
with $\cB^0$ and $\cB_i$ as in eq.~\eqref{eq:AER} and $D = \eta/w$. The partition function becomes
\begin{equation}
Z_{\rm dual} = \int\frac{\cD h_{\mu\nu}}{\mathrm{Diff}}\;\exp\Big[-\int\dd^3x\,\Big(\frac{\big(\cE^T_{ij}-D\,S_{ij}[\cB]\big)^2}{8T_0\eta}
+ \frac{\big(\cE_{kk}-2c_s^2\cB^0-\frac{2\zeta}{w}\pa_t\cB^0\big)^2}{16T_0\zeta}\Big)\Big],
\end{equation}
that is,
\begin{equation}
S_{\rm dual}[h] = \frac{\ii}{8T_0\eta}\int\dd^3x\,\big(\cE^T_{ij}-D\,S_{ij}[\cB]\big)^2
+ \frac{\ii}{16T_0\zeta}\int\dd^3x\,\Big(\cE_{kk}-2c_s^2\cB^0-\frac{2\zeta}{w}\,\pa_t\cB^0\Big)^2 .
\label{eq:fluid-Sdual}
\end{equation}
The action contains at most two time derivatives of $h$ and is manifestly diffeomorphism invariant. As for diffusion, it is a stochastic, response-integrated representation rather than a doubled SK gauge theory.

The centre of the weight~\eqref{eq:fluid-Sdual} is
\begin{equation}
\cE^T_{ij} = D\,S_{ij}[\cB],\qquad \cE_{kk} = 2c_s^2\,\cB^0 + \frac{2\zeta}{w}\,\pa_t\cB^0 .
\label{eq:fluid-centre}
\end{equation}
Write the second Bianchi identity~\eqref{eq:fluid-Bianchi} as $\pa_t\cB_j+\tfrac12\pa_j\cE_{kk}-\pa_i\cE^T_{ij}=0$, and use $\pa_iS_{ij}[\cB]=\nabla^2\cB_j$ and, from the first identity, $\pa_t\cB^0=-\pa_k\cB_k$. On the centre~\eqref{eq:fluid-centre} the Bianchi identities then become
\begin{equation}
\pa_t \cB^0 + \pa_i \cB_i = 0,\qquad \pa_t \cB_i + c_s^2\pa_i \cB^0 - D\nabla^2 \cB_i - \frac{\zeta}{w}\,\pa_i\pa_k \cB_k = 0 .
\label{eq:fluid-NS}
\end{equation}
By the dictionary~\eqref{eq:fluid-dictionary}, $e=\cB^0$ and $g_i=\cB_i$, so eq.~\eqref{eq:fluid-NS} is linearized Navier--Stokes in $d=2$, and the centre~\eqref{eq:fluid-centre} is the constitutive relation $\Pi_{ij}=\Pc_{ij}[e,g]$, i.e.\ $q_{ij}=0$. The magnetic fields of $h_{\mu\nu}$ thus carry the shear and sound modes, which we analyse in section~\ref{sec:fluid-dynamics}.

The DKMS symmetry again survives the duality. DKMS acts on the stress tensor as time reversal, with $T^{00}=\cB^0$ and $T_{ij}=\Pi_{ij}=\delta_{ij}\cE_{kk}-\cE_{ij}$ even and $T^0{}_i=\cB_i$ odd. Through eqs.~\eqref{eq:AER} and~\eqref{eq:fluid-dictionary} it therefore acts on the dual potential as $\Tilde{h}_{00}(t,\mathbf{x})=h_{00}(-t,\mathbf{x})$, $\Tilde{h}_{ij}(t,\mathbf{x})=h_{ij}(-t,\mathbf{x})$ and $\Tilde{h}_{0i}(t,\mathbf{x})=-h_{0i}(-t,\mathbf{x})$, under which $A_{ij}$ and $\cB_i$ are odd while $\cB_0$ and $\cE_{ij}$ are even. The dual action then transforms a
\begin{equation}
S_{\rm dual}[\Tilde{h}] - S_{\rm dual}[h] = -\frac{\ii}{T_0}\int\dd t\,\pa_t F,\qquad
F = \int\dd^2x\,\Big[\frac{\cB_i\cB_i}{2w} + \frac{c_s^2\,\cB_0^2}{2w}\Big],
\label{eq:fluid-KMS}
\end{equation}
with $F$ the linearized free energy~\eqref{eq:fluid-free-energy} evaluated on $e=\cB_0$, $g_i=\cB_i$. As for diffusion, eq. \eqref{eq:fluid-KMS} is detailed balance for the dual weight. Once external sources are introduced consistently with the DKMS symmetry, it implies the classical fluctuation–dissipation theorem~\cite{Glorioso:2018wxw,Agarwal:1972,Aron:2010,Sieberer:2015hba}.

As in the diffusive case, eq.~\eqref{eq:fluid-Sdual} is a pure Gaussian weight. It contains no real term, and in particular no Einstein--Hilbert--type kinetic term for $h_{\mu\nu}$. No such term can be added: after integrating out the response fields, $e^{\ii S_{\rm dual}}$ is a probability density over fluctuating configurations, so $S_{\rm dual}$ must be purely imaginary. Reversible physics enters only through the centre of the Gaussian, while the transport coefficients fix its width. For a fluid, the centre is fixed by the densities alone: the stress is not a thermodynamic variable, and the only reversible stress---the pressure---is fixed by the energy density $\cB_0$. Independently, in three spacetime dimensions the linearized Einstein equations have no propagating solutions~\cite{Deser:1983tn,Carlip:1998uc,Hinterbichler:2011tt}, so even in an ordinary gauge theory a symmetric-tensor gauge field carries no local degrees of freedom.

The second term of eq.~\eqref{eq:fluid-Sdual} is singular as $\zeta\to0$, but the limit is well defined. The Gaussian becomes the delta functional $\delta[\cE_{kk}-2c_s^2\cB_0]$, which imposes the ideal equation of state $\Pi_{kk}=\cE_{kk}=2c_s^2\cB_0$ exactly on every configuration in the path integral. The limit covers conformal fluids, for which tracelessness of the stress tensor forces both $\zeta=0$ and, in three spacetime dimensions, $c_s^2=\tfrac12$~\cite{Baier:2007ix,Kovtun:2012rj}. In that case the constraint is precisely $T^\mu{}_\mu=-\cB_0+\cE_{kk}=0$. With the mostly-plus metric, eq.~\eqref{eq:T-from-h} gives $T^\mu{}_\mu=\pa^\mu\pa^\nu h_{\mu\nu}-\Box h^\mu{}_\mu\equiv\mathcal{R}$, the linearized Ricci scalar of the spacetime perturbation $h_{\mu\nu}$, so the constraint says that $\mathcal{R}$ vanishes. It should not be confused with the magnetic field $\cB_0$, which is the linearized curvature of the spatial metric $h_{ij}$.

\subsection{Higher-form symmetries}\label{sec:higher-form-fluid}

The Bianchi identities~\eqref{eq:fluid-Bianchi} state $\pa_\mu T^{\mu\nu}=0$ off shell, so the translation currents $T^{\mu\nu}$ are conserved, with charges $P^\nu=\int\dd^2x\,\cB^\nu$, the energy and momentum. Since $T^{\mu\nu}$ is symmetric, $\pa_\mu\big(x^\lambda T^{\mu\nu}-x^\nu T^{\mu\lambda}\big)=T^{\lambda\nu}-T^{\nu\lambda}=0$, and the Lorentz currents are conserved as well, with charges $\int\dd^2x\,\big(x^\lambda\cB^\nu-x^\nu\cB^\lambda\big)$. These \emph{magnetic} symmetries are the 0-form Poincar\'e symmetries. By eq.~\eqref{eq:AER}, $\cB^0=\pa_a(\pa_ah_{kk}-\pa_bh_{ab})$ and $\cB_i=\pa_j\cA_{ij}-\pa_i\cA_{kk}$ are total spatial derivatives, so $P^\nu$ is a boundary flux of $h_{\mu\nu}$ at infinity, as $\int\dd^2x\,B$ is for diffusion. As for diffusion, the action~\eqref{eq:fluid-Sdual} depends on $h_{\mu\nu}$ only through $T^{\mu\nu}[h]$.

The electric side follows the same logic. Define the symmetric conjugate $\Upsilon_{\mu\nu}$ by
$\delta S_{\rm dual}=\int\dd^3x\,\Upsilon_{\mu\nu}\,\delta T^{\mu\nu}[h]$, where the components of $T^{\mu\nu}$ are varied as independent fields and the pair $T^{0i}=T^{i0}$ counts twice, so that $\delta S_{\rm dual}/\delta g_i=2\Upsilon_{0i}$. Since $\pa_\mu T^{\mu\nu}[h]$ vanishes identically, $\Upsilon_{\mu\nu}$ is defined only up to $\Upsilon_{\mu\nu}\to\Upsilon_{\mu\nu}+\pa_\mu\Xi_\nu+\pa_\nu\Xi_\mu$. This ambiguity drops out of $T^{\mu\nu}[\Upsilon]$, and also of the charges $q_\delta$ defined below, since it shifts $\star\mathcal{S}_\delta$ by an exact form. Because the operator
in eq.~\eqref{eq:T-from-h} is self-adjoint,
\begin{equation}
\delta S_{\rm dual}=\int\dd^3x\;T^{\beta\delta}[\Upsilon]\,\delta h_{\beta\delta},
\end{equation}
so the equation of motion of $h_{\mu\nu}$ is $T^{\mu\nu}[\Upsilon]=0$: the linearized
Einstein tensor of the conjugate vanishes. This is the analogue of $\dd\vartheta=0$.
In three dimensions it states that $\Upsilon$ is flat, hence locally a linearized
diffeomorphism, and the parent action~\eqref{eq:fluid-SP} identifies the gauge parameter:
\begin{equation}
\Upsilon_{\mu\nu}\;\longleftrightarrow\;\pa_{(\mu}\psi_{\nu)} ,
\end{equation}
up to contact terms, with $\pa_{(\mu}\psi_{\nu)}\equiv\tfrac12\big(\pa_\mu\psi_\nu+\pa_\nu\psi_\mu\big)$, i.e.\ the symmetrized gradient of the $a$-type translation Goldstones.

The electric shifts $h\to h+\varpi$ with $T[\varpi]=0$ are parametrized by the same space
of flat symmetric tensors as the on-shell $\Upsilon_{\mu\nu}$, exactly as $\dd\lambda=0$ for diffusion. For arbitrary $\varpi$,
\begin{equation}
\delta S_{\rm dual}=\frac12\int\dd^3x\;\mathcal{S}^{\alpha\beta}{}_\delta\big(\pa_\alpha\varpi_{\beta}{}^\delta-\pa_\beta\varpi_{\alpha}{}^\delta\big),\qquad
\mathcal{S}^{\alpha\beta}{}_\delta=\eps_\delta{}^{\gamma\nu}\eps^{\alpha\beta\mu}\pa_\gamma \Upsilon_{\mu\nu},
\label{eq:fluid-JOmega}
\end{equation}
and $\pa_\alpha\mathcal{S}^{\alpha\beta}{}_\delta=-T^{\beta}{}_\delta[\Upsilon]$, so the bi-form current $\mathcal S$ is conserved on shell. With $\mathcal K^{\alpha\beta}{}_\nu=\eps^{\alpha\beta\mu}\Upsilon_{\mu\nu}$, the identity
\begin{equation}\label{eq:symm-off-shell}
\pa_\alpha\mathcal{K}^{\alpha\beta}{}_\nu = -\,\eps_{\nu\delta\alpha}\,\mathcal{S}^{\alpha\beta\delta},
\end{equation}
which holds off shell because $\Upsilon$ is symmetric, implies that the $x$-weighted partner
\begin{equation}
\mathcal{J}^{\alpha\beta}{}_\nu=\mathcal K^{\alpha\beta}{}_\nu+\eps_{\nu\delta\rho}\,x^\rho\,\mathcal{S}^{\alpha\beta\delta}
\end{equation}
is conserved on shell as well. The conservation of $\mathcal{J}$ is therefore not an independent statement: it follows from the conservation of $\mathcal{S}$.
The charges of the 2-form currents are integrals over closed curves $\gamma$,
\begin{equation}
q_\delta[\gamma]=\oint_\gamma\star\mathcal{S}{}_\delta \,,\qquad d_\nu[\gamma]=\oint_\gamma\star\mathcal{J}{}_\nu\,,
\end{equation}
where $(\star J)_\mu\equiv\tfrac12\eps_{\mu\alpha\beta}J^{\alpha\beta}$. Because $\mathcal{J}$ depends explicitly on $x$, a translation $x^\rho\to x^\rho+a^\rho$ mixes the two families,
\begin{equation}
d_{\nu}\;\to\;d_{\nu}+\eps_{\nu\delta\rho}\,a^\rho\,q^\delta,
\label{eq:fluid-QLshift}
\end{equation}
so the $d$ charges do not commute with translations, $[P_\rho,d_{\nu}]\propto\eps_{\nu\delta\rho}q^\delta$. This is the algebra of a (relativistic) dipole symmetry, here realized by higher-form charges\footnote{Gauge theories of a spacetime dipole symmetry with a scalar monopole charge and restricted gauge transformations $\delta A_{\mu\nu}=\pa_\mu\pa_\nu\Lambda$ have been constructed in refs.~\cite{Bertolini:2022ijb,Bertolini:2023juh,Afxonidis:2023pdq}, where their relation to linearized gravity is emphasized. Here the gauge symmetry is the full linearized diffeomorphism group, and the dipole-like structure appears instead among the electric higher-form charges.}.
Such ``non-uniform'' higher-form symmetries resemble those of fracton gauge theories, in which the analogous commutator with spatial translations restricts the mobility of the charged objects~\cite{Hirono:2022dci,Gromov:2019waa,Pretko:2017kvd,Pea-Bentez2023}.

Because of the identity~\eqref{eq:symm-off-shell}, the conservation of the dipole-like charges $d$ is an immediate consequence of the conservation of the monopole-like charges $q$. Suppose instead that eq.~\eqref{eq:symm-off-shell} were not an identity, but an independent balance law, $\pa_\alpha\mathcal{K}^{\alpha\beta}{}_\nu+\eps_{\nu\delta\alpha}\mathcal{S}^{\alpha\beta\delta}=s^\beta{}_\nu$, with a source of its own. Then $\pa_\alpha\mathcal{J}^{\alpha\beta}{}_\nu=s^\beta{}_\nu$ on shell, and a conserved $d$ charge would require an additional, independent current whose divergence cancels $s^\beta{}_\nu$, as a spin current does for angular momentum. In that case $d$ charge could be carried intrinsically, like a spin. A charged object could trade the first moment of $q$ for intrinsic $d$ charge, and only the sum would be constrained. Since eq.~\eqref{eq:symm-off-shell} is an identity, no object carries intrinsic $d$ charge, and the $d$ charges are fixed by the first moments of the $q$ charges alone.

The same distinction separates symmetric \cite{Pretko:2017kvd} from Cosserat elasticity \cite{Gromov:2019waa}. Rewriting the results of ref.~\cite{Gromov:2019waa} in the language of ref.~\cite{Hirono:2022dci}, the defects of Cosserat elasticity in two spatial dimensions are the charged objects of two electric 2-form currents of the dual gauge theory, which we call $f$ and $F_i$ (with $i=1,2$). Up to normalization and sign conventions, the disclination (Frank) charge and its first moment, the dislocation charge (the Burgers vector rotated by $\pi/2$), read
\begin{equation}
q[\gamma]=\oint_\gamma\star f,\qquad d_i[\gamma]=\oint_\gamma\big(\star F_i+x_i\star f\big),
\label{eq:cosserat-charges}
\end{equation}
so that $[P_i,d_j]\propto\delta_{ij}q$, which, up to a rotation of $d_i$ by $\pi/2$, is the non-relativistic analog of the algebra found here. Cosserat elasticity, however, also keeps an independent orientation angle $\theta$. On the elastic side,
\begin{equation}
    q[\gamma]\sim\oint_\gamma\dd\theta,\qquad d_i[\gamma]\sim\oint_\gamma\big(\eps_{ij}\dd u_j+x_i\dd\theta\big).
\label{eq:cosserat-charges2}
\end{equation}
Since $\theta$ is not tied to the displacement, the term $\oint_\gamma\eps_{ij}\dd u_j$ is independent of the first moment of $q$, and defects can carry intrinsic, spin-like $d$ charge.
The symmetric elasticity case is reached by locking the orientation angle to the displacement field, $\theta\sim\eps_{ij}\partial_iu_j$, similar to the linearized inverse-Higgs constraint in the coset formulation of hydrodynamics, $\theta^\mu\sim\epsilon^{\mu\nu\rho}\partial_\nu\psi_\rho$, discussed in \cite{Landry:2019iel,Firat:2025thesis,Arcangeli:2025hotwater}. This strongly suggests that a gauge theory whose charged objects carry intrinsic translational higher-form charge is dual to spin hydrodynamics~\cite{Gallegos2023HydrodynamicsTorsion}.

\subsection{Dynamics and spectra}
\label{sec:fluid-dynamics}

We work in Fourier space. By rotational invariance we again take $\vk=k\,\hat{\mathbf{x}}$, and we work in the Coulomb gauge $\pa_ih_{ij}=0$, $\pa_ih_{0i}=0$, i.e.\ $h_{xx}=h_{xy}=h_{0x}=0$. The remaining components are $h_{00}$, $h_{0y}$ and $h_{yy}$. By eq.~\eqref{eq:AER},
\begin{equation}
\begin{gathered}
\cB_0=-k^2h_{yy},\qquad \cB_x=-k\omega\,h_{yy},\qquad \cB_y=k^2h_{0y},\\
\cE_{xx}=-k^2h_{00},\qquad \cE_{xy}=-k\omega\,h_{0y},\qquad \cE_{yy}=-\omega^2h_{yy},
\end{gathered}
\label{eq:fluid-coulomb-fields}
\end{equation}
so that, by the dictionary~\eqref{eq:fluid-dictionary},
\begin{gather*}
e=-k^2h_{yy},\qquad g_x=-k\omega\,h_{yy},\qquad g_y=k^2h_{0y},\\
\Pi_{xx}=-\omega^2h_{yy},\qquad \Pi_{xy}=k\omega\,h_{0y},\qquad \Pi_{yy}=-k^2h_{00}.
\end{gather*}
The component $h_{yy}$ thus carries the energy and the longitudinal momentum $g_L=g_x$, and $h_{0y}$ carries the transverse momentum $g_T=g_y$. The time component $h_{00}$ carries only the stress $\Pi_{yy}$. In terms of these components, eq.~\eqref{eq:fluid-Sdual} becomes
\begin{equation}
S_{\rm dual} = \ii\int_{\omega,\vk}\bigg\{\frac{\big|\tilde y+\ii D\omega k^2\,h_{yy}\big|^2}{4T_0\eta}
+ \frac{k^2\big(\omega^2+D^2k^4\big)\,|h_{0y}|^2}{4T_0\eta}
+ \frac{\big|\tilde y-\big(\omega^2-c_s^2k^2+\ii\frac{\zeta}{w}\,\omega k^2\big)h_{yy}\big|^2}{4T_0\zeta}\bigg\},
\label{eq:coulomb-action}
\end{equation}
where
\begin{equation*}
\tilde y\equiv\tfrac12\big(\omega^2h_{yy}-k^2h_{00}\big).
\end{equation*}
The first and third terms are the traceless and trace channels of eq.~\eqref{eq:fluid-Sdual}, restricted to longitudinal configurations. We write $e^{\ii S_{\rm dual}}=\exp\big[-\tfrac12\int_{\omega,\vk}\mathbf{h}^\dagger\mathbf{K}\,\mathbf{h}\big]$ with $\mathbf{h}=(h_{00},h_{0y},h_{yy})^T$. The matrix $\mathbf{K}$ is real and symmetric, with
\begin{equation}
\begin{gathered}
K_{00,00} = \frac{(\eta+\zeta)\,k^4}{8T_0\eta\zeta},\qquad
K_{00,0y} = K_{0y,yy} = 0,\qquad
K_{00,yy} = -\,k^2\,\frac{2\eta c_s^2k^2-(\eta-\zeta)\,\omega^2}{8T_0\eta\zeta},\\
K_{0y,0y} = \frac{k^2\big(\omega^2+D^2k^4\big)}{2T_0\eta},\qquad
K_{yy,yy} = \frac{c_s^2k^2\big(c_s^2k^2-\omega^2\big)}{2T_0\zeta}+\frac{(\eta+\zeta)\,k^4\omega^2}{2T_0w^2}+\frac{(\eta+\zeta)\,\omega^4}{8T_0\eta\zeta},
\end{gathered}
\label{eq:fluid-K}
\end{equation}
where the index pairs $00$, $0y$, $yy$ label $h_{00}$, $h_{0y}$, $h_{yy}$, and $D=\eta/w$. The shear component $h_{0y}$ decouples, while $h_{00}$ and $h_{yy}$ mix. The determinant is
\begin{equation*}
\det\mathbf{K} = \frac{k^6\,\big(\omega^2+D^2k^4\big)\,\Delta_s}{32\,T_0^3\,\eta^2\zeta},\qquad
\Delta_s\equiv\big(\omega^2-c_s^2k^2\big)^2+\Gamma^2\omega^2k^4,\qquad \Gamma=\frac{\eta+\zeta}{w}.
\end{equation*}
Its zeros in the complex $\omega$ plane are those of the shear factor $\omega^2+D^2k^4$ and of the sound factor $\Delta_s$, while the remaining factor $k^6$ does not depend on $\omega$. Inverting $\mathbf{K}$ gives the the symmetric correlators
\begin{equation}
\begin{gathered}
\langle h_{0y}h_{0y}\rangle = \frac{2T_0\eta}{k^2\big(\omega^2+D^2k^4\big)},\qquad
\langle h_{yy}h_{yy}\rangle = \frac{2T_0(\eta+\zeta)}{\Delta_s},\qquad
\langle h_{00}h_{yy}\rangle = 2T_0\,\frac{2\eta c_s^2k^2-(\eta-\zeta)\,\omega^2}{k^2\,\Delta_s},\\
\langle h_{00}h_{00}\rangle = \frac{8T_0\,\eta\zeta}{(\eta+\zeta)\,k^4}
+ \frac{2T_0\big[(\eta-\zeta)\,\omega^2-2\eta c_s^2k^2\big]^2}{(\eta+\zeta)\,k^4\,\Delta_s},
\end{gathered}
\label{eq:fluid-prop}
\end{equation}
while the correlators of $h_{0y}$ with $h_{00}$ and $h_{yy}$ vanish.

\paragraph{Shear sector.} By eqs.~\eqref{eq:fluid-coulomb-fields} and~\eqref{eq:fluid-prop}, the transverse momentum spectrum is
\begin{equation}
\langle g_T(\omega,\vk)\,g_T(-\omega,-\vk)\rangle = k^4\,\langle h_{0y}h_{0y}\rangle = \frac{2T_0\eta\,k^2}{\omega^2+D^2k^4}.
\label{eq:fluid-spectrum-shear}
\end{equation}
Since $|h_{0y}|^2=|g_T|^2/k^4$, the $h_{0y}$ term of eq.~\eqref{eq:coulomb-action} can equivalently be written as $\frac{\ii}{4T_0\eta}\int_{\omega,\vk}|(-\ii\omega+Dk^2)\,g_T|^2/k^2$. This is the Onsager--Machlup weight of the stochastic shear equation $(-\ii\omega+Dk^2)\,g_T=-\ii k\,\xi_{xy}$, with $\langle\xi_{xy}\xi_{xy}\rangle=2T_0\eta$ from eq.~\eqref{eq:fluid-noise}. The shear sector thus has the form of the density sector of the diffusion dual, with $n\to g_T$, $\sigma\to\eta$ and $\chi\to w$, at the same diffusion constant $D=\eta/w$. Its poles are $\omega=\pm\ii Dk^2$, and the one in the lower half plane is the shear mode, $\omega_{\rm shear}=-\ii Dk^2$. Integration over $\omega/2\pi$ gives $\langle g_Tg_T\rangle=T_0w$, so the momentum susceptibility is $\chi_{gg}=w$.

\paragraph{Sound sector.} By eqs.~\eqref{eq:fluid-coulomb-fields} and~\eqref{eq:fluid-prop}, the energy spectrum is
\begin{equation}
\langle e(\omega,\vk)\,e(-\omega,-\vk)\rangle = k^4\,\langle h_{yy}h_{yy}\rangle = \frac{2T_0(\eta+\zeta)\,k^4}{(\omega^2-c_s^2k^2)^2+\Gamma^2\omega^2k^4},
\label{eq:fluid-spectrum-sound}
\end{equation}
and $\langle e\,g_T\rangle=0$. Equivalently, $h_{00}$ enters eq.~\eqref{eq:coulomb-action} only through $\tilde y$, and only algebraically, and the change of variables $h_{00}\to \tilde y$ is field independent and nonsingular for $k\neq0$. Integrating out $\tilde y$ merges the first and third Gaussians into one,\footnote{At $\zeta=0$ the third Gaussian of eq.~\eqref{eq:coulomb-action} becomes a delta functional that fixes $\tilde y=(\omega^2-c_s^2k^2)\,h_{yy}$, and substituting it reproduces eq.~\eqref{eq:fluid-Sfourier} at $\zeta=0$.}
\begin{equation}
S_{\rm dual} = \frac{\ii}{4T_0\eta}\int_{\omega,\vk}k^2\big(\omega^2+D^2k^4\big)\,|h_{0y}|^2
+ \frac{\ii}{4T_0(\eta+\zeta)}\int_{\omega,\vk}\big|\omega^2-c_s^2k^2+\ii\Gamma\omega k^2\big|^2\,|h_{yy}|^2 .
\label{eq:fluid-Sfourier}
\end{equation}
Since $|h_{yy}|^2=|e|^2/k^4$, the sound term is the Onsager--Machlup weight of the stochastic sound equation $(\omega^2-c_s^2k^2+\ii\Gamma\omega k^2)\,e=k^2\xi_{xx}$, with $\langle\xi_{xx}\xi_{xx}\rangle=2T_0(\eta+\zeta)$ from eq.~\eqref{eq:fluid-noise}. The poles of eq.~\eqref{eq:fluid-spectrum-sound} are the zeros of $\Delta_s$. Those in the lower half plane are the sound modes,
\begin{equation}
\omega_{\rm sound} = \pm c_sk - \frac{\ii}{2}\,\Gamma k^2 + O(k^3),
\label{eq:fluid-modes}
\end{equation}
and their complex conjugates sit in the upper half plane. With $\int\frac{\dd\omega}{2\pi}\,[(\omega^2-\omega_0^2)^2+\gamma^2\omega^2]^{-1}=1/(2\gamma\omega_0^2)$, integration over $\omega/2\pi$ gives $\langle ee\rangle=T_0w/c_s^2$. This is the correct static susceptibility $\chi_{ee}=w/c_s^2$, which follows from $\pa\varepsilon/\pa T=s/c_s^2$ and $w=sT_0$.

\paragraph{Stress sector.} The time component $h_{00}$ enters only $\Pi_{yy}=-k^2h_{00}$. This is the one stress component that the conservation laws $-\ii\omega\,g_j+\ii k\,\Pi_{xj}=0$ leave undetermined. In position space it is the term $\Pi_{ij}\supset(\delta_{ij}\nabla^2-\pa_i\pa_j)h_{00}$, which is identically divergence free. The time component $h_{00}$ is thus an Airy stress function. By eq.~\eqref{eq:fluid-prop},
\begin{equation*}
\langle \Pi_{yy}\,\Pi_{yy}\rangle = k^4\langle h_{00}h_{00}\rangle
= \frac{8T_0\,\eta\zeta}{\eta+\zeta}
+ \frac{2T_0\big[(\eta-\zeta)\,\omega^2-2\eta c_s^2k^2\big]^2}{(\eta+\zeta)\,\Delta_s}.
\end{equation*}
The first term has no pole and is white in time. By eq.~\eqref{eq:fluid-noise}, $\langle\xi_{xx}\xi_{yy}\rangle=2T_0(\zeta-\eta)$ and $\langle\xi_{yy}\xi_{yy}\rangle=2T_0(\eta+\zeta)$. The first term is therefore the variance of the part of $\xi_{yy}$ uncorrelated with $\xi_{xx}$, the noise that drives sound. It carries neither energy nor momentum, like the transverse current noise carried by $b_0$ in the diffusion dual. The second term is the stress transmitted through the sound pole, by the mixing of $h_{00}$ with $h_{yy}$. Unlike $b_0$, therefore, $h_{00}$ does not decouple. In both duals the noise-only potential is the time component of the gauge field in Coulomb gauge. As the scalar potential of electrodynamics in Coulomb gauge, it enters only the electric field, without time derivatives, and carries no density. For $b_0$ the propagator is purely instantaneous, while $h_{00}$ also inherits the sound pole through its mixing with $h_{yy}$.

\subsection{Comparison with the diffusion dual}
\label{sec:dictionary}
Table~\ref{tab:dictionary} places side by side the dictionaries of the two duals, relating the hydrodynamic variables of charge diffusion (section~\ref{sec:diffusion}) and of the viscous fluid to their dual potentials. In both cases the conservation laws are Bianchi identities of the dual potential, the dual action is the purely dissipative Gaussian weight, and the electric currents are winding currents of the respective response Goldstones $\psi$ and $\psi_\nu$.

\begin{table}[H]
\centering
\renewcommand{\arraystretch}{1.25}
\begin{tabular}{@{}lll@{}}
\toprule
 & Diffusion & Viscous fluid \\
\midrule
Dual potential & $b_\mu$ & $h_{\mu\nu}=h_{\nu\mu}$ \\
Gauge symmetry & $\delta b_\mu=\pa_\mu\Lambda$ & $\delta h_{\mu\nu}=\pa_\mu\xi_\nu+\pa_\nu\xi_\mu$ \\
Noise-only potential & $b_0$ (Coulomb gauge) & $h_{00}$ (Coulomb gauge) \\
Density & $n=B/2\pi$ & $e=\cB^0$ (linearized spatial curvature) \\
Flux & $j_i=-\eps_{ij}E_j/2\pi$ & $g_i=\cB_i$ \\
Second-level flux & --- & $\Pi_{ij}=\delta_{ij}\cE_{kk}-\cE_{ij}$ \\
Magnetic symmetry (off shell) & $\pa_tB-\eps_{ij}\pa_iE_j=0$ & Bianchi identities \eqref{eq:fluid-Bianchi} \\
Electric shift & $b_\mu\to b_\mu+\lambda_\mu$, $\dd\lambda=0$ & $h_{\mu\nu}\to h_{\mu\nu}+\varpi_{\mu\nu}$, $T^{\mu\nu}[\varpi]=0$ \\
Electric symmetry (on shell) & $\pa_\alpha\mathcal{J}^{\alpha\beta}=0$ & $\pa_\alpha\mathcal{S}^{\alpha\beta}{}_\delta=0$ (and hence $\pa_\alpha\mathcal{J}^{\alpha\beta}{}_\nu=0$) \\
\bottomrule
\end{tabular}
\caption{Side-by-side dictionary of the diffusion and viscous-fluid duals. }
\label{tab:dictionary}
\end{table}

\section{Discussion}
\label{sec:discussion}

We have shown that the classical, linearized fluctuating hydrodynamics of an ordinary dissipative system can be rewritten exactly as a gauge theory whose Bianchi identities are the conservation laws. The response fields, which enforce conservation in the Schwinger--Keldysh effective theory, are integrated out against a Gaussian first-order form of the flux. The resulting constraints are then solved by a dual potential: an abelian gauge field $b_\mu$ for charge diffusion and a symmetric tensor $h_{\mu\nu}$ with linearized diffeomorphism invariance for a viscous fluid. In both cases the dual action is purely the dissipative Gaussian weight. Reversible physics enters only through its centre, and the transport coefficients set its width. The electric sectors realize a 1-form symmetry for diffusion and a dipole-like bi-form symmetry for the fluid, whose currents are winding currents of the response Goldstones.

The derivation assumes linearization about a fluid at rest, the Landau frame, flat space, and smooth, noncompact fields on contractible patches. It does not include topological defects, and it does not establish a duality at finite $\hbar$ on the full Schwinger--Keldysh contour. Within these assumptions the dual reproduces the hydrodynamic modes, the symmetric correlators and static susceptibilities, and the dynamical KMS symmetry. In the remainder of this section we relate the construction to four existing dualities: fracton--elasticity duality, the open-system particle--vortex duality of ref.~\cite{Xu:2026pvd}, and the lattice duality of the compact KPZ equation.

\paragraph{Fracton--elasticity duality.} Momentum conservation, the spatial components $\nu=i$ of the Bianchi identities~\eqref{eq:fluid-Bianchi}, is by itself the Bianchi identity of the rank-2 symmetric tensor gauge theory of fracton--elasticity duality~\cite{Pretko:2017kvd}. In this theory $\cA_{ij}$ is the symmetric gauge field, $h_{00}$ the scalar potential and $\xi_0$ the single scalar gauge parameter, with $\delta \cA_{ij}=-2\pa_i\pa_j\xi_0$. The stress is $\Pi_{ij}=\eps_{ia}\eps_{jc}\cE_{ac}$, and the momentum is the dual magnetic field $\cB_i=-\eps_{ij}\eps_{ab}\pa_a\cA_{bj}$. Energy conservation adds one more requirement: $\cA_{ij}$ must be the time derivative of a symmetric tensor $h_{ij}$, and this restores the spatial $\xi_i$ as gauge parameters. In a crystal the stress is a thermodynamic variable. The elastic energy is quadratic in it, and its Legendre transform gives the dual a real, Maxwell-like action that propagates phonons. In a fluid the shear stress carries no energy: there is no shear modulus, and the only reversible stress is the pressure, which is fixed by the energy density. The dual action therefore contains no reversible term in $\Pi_{ij}$. It is the dissipative Gaussian centred on the constitutive relation, eq.~\eqref{eq:fluid-Sdual}. The same holds for the diffusion dual, eq.~\eqref{eq:diff-Sdual}, which has no Maxwell term even though one would propagate a photon in $2+1$ dimensions; the superfluid dual of ref.~\cite{Xu:2026pvd}, by contrast, acquires such a term from the superfluid stiffness. What is specific to $2+1$ dimensions is a separate fact: linearized gravity has no local degrees of freedom, so the symmetric-tensor gauge structure could not propagate anything even if an Einstein--Hilbert term were added. In higher dimensions, where the dual potentials are mixed-symmetry fields, a kinetic term could in general propagate, and its absence becomes a nontrivial feature of the stochastic dual.

\paragraph{Relation to the open-systems particle--vortex duality.} Xu and Fisher~\cite{Xu:2026pvd} organize the hydrodynamic phases of a decohered rotor model by the strong or weak character of the charge symmetry and by the pattern of its spontaneous breaking. They show that each phase has a dual description in terms of the vortex symmetry and an emergent electric 1-form symmetry. In $d$ spatial dimensions, model-F hydrodynamics of an $n$-form symmetry is dual to model-A hydrodynamics of a $(d-n-1)$-form symmetry. Three points of contact with the present work stand out.

The first is diffusion. Our dual eq.~\eqref{eq:diff-Sdual} reproduces their model-F dual, here derived as an exact, local action from the hydrodynamic effective field theory. Both share the diffusive pole $\omega=-\ii Dk^2$ of the flux $B=2\pi n$. The role of their vortex density, the source of the dual Gauss law, is played here by $\pa_iE_i/2\pi=\eps_{ij}\pa_ij_j$, the vorticity of the fluctuating charge current, which is carried by $b_0$ and is a smooth, white noise field, eq.~\eqref{eq:diff-jj}.

The second is the compact KPZ problem. Weak-symmetry (model-A) dynamics in the superfluid phase, with relaxing density, diffusing phase, and a dual magnetic flux slaved to the curl of the dual electric field, has the structure of the dual electrodynamics of refs.~\cite{Wachtel:2016edu,Sieberer:2016lat} at vanishing KPZ nonlinearity. The modified Faraday law $\nabla\times\mathbf{E}+B/D=0$ appears to be the limit in which the flux relaxation rate is large. The compact KPZ dual and our diffusion dual then sit at the weak-symmetry and strong-symmetry ends of a single dual framework.

The third is the viscous fluid. Ref.~\cite{Xu:2026pvd} anticipates an extension of their framework to the Navier--Stokes equation. Section~\ref{sec:fluid} gives the linearized, classical version of such a dual, and shows that energy and momentum go beyond the $n$-form pattern. Translations give a vector-valued family of dual one-forms, and symmetry of the stress tensor locks them into a symmetric tensor with linearized-diffeomorphism gauge symmetry. The candidate dual symmetry is a shift of $h_{\mu\nu}$ by configurations with vanishing linearized Einstein tensor. In three dimensions these are locally pure gauge, so, as for the 1-form shift, its content is entirely global. Identifying the microscopic open-system dynamics that realizes this structure, and the corresponding pattern of strong and weak symmetry breaking, is an interesting open problem.

\paragraph{Relation to the compact KPZ duality.} The closest non-equilibrium antecedent of the present construction is the lattice duality of Sieberer, Wachtel, Altman and Diehl for the compact KPZ equation~\cite{Sieberer:2016lat}. That duality derives, from a lattice MSR functional, the dual electrodynamics proposed in ref.~\cite{Wachtel:2016edu} for the phase of a two-dimensional driven--dissipative condensate. The two constructions share their architecture. Each starts from an MSR functional and rewrites it in first-order form in terms of a current. Each then obtains a constraint by integrating out one set of fields, solves it with a curl parametrization, and arrives at a dual gauge field whose magnetic field is a density. They differ in three respects.

The first difference is \emph{which sector is dualized}. In a driven--dissipative condensate particle number is not conserved. Only a residual U(1) symmetry survives, and its Noether current is the \emph{response} current. Accordingly, ref.~\cite{Sieberer:2016lat} integrates out the physical compact phase $\theta$ and imposes continuity on the response density and current, $\Delta_t\tilde n+\nabla\cdot\tilde{\mathbf{j}}=0$, which are then written as the curl of response potentials. Here charge and energy--momentum are genuinely conserved. We integrate out the response fields and impose conservation on the \emph{physical} fluctuating flux. In the language of open quantum systems this is the difference between a weak and a strong symmetry~\cite{Buca:2012zz,Albert:2014}, the distinction that also organizes the dual hydrodynamics of ref.~\cite{Xu:2026pvd}. A weak symmetry acts identically on both branches of the Schwinger--Keldysh contour and implies conservation of the response current only. A strong symmetry acts on each branch separately and implies, in addition, conservation of the physical current, which is the current dualized here.

The second difference is \emph{compactness}. In the compact KPZ problem the response density is integer valued, so the MSR delta function becomes a Fourier sum. A dynamical Villain approximation then introduces integer link currents, and Poisson summation replaces the integer dual potentials by continuous ones at the price of integer vortex charges and currents. These source the dual Gauss and Amp\`ere laws, and vortex-number conservation follows from restoring gauge invariance of the dual action. In our construction all fields are smooth. The divergence $\nabla\cdot\mathbf{E}$, which is $2\pi$ times the vorticity of the current, is a smooth, unquantized noise field, and the 1-form shift symmetry of the dual is pure gauge. The compact KPZ duality thus shows concretely the global structure that a higher-form formulation must supply (section~\ref{sec:intro}): vortex worldlines become the electrically charged objects of the dual gauge field. There is a price. The dynamical Villain form is not controlled by a large-stiffness expansion (see appendix~A of ref.~\cite{Sieberer:2016lat}), whereas the Gaussian rewriting of section~\ref{sec:diffusion} is exact at linear order. Including compactness here would reintroduce this issue.

The third difference is \emph{the form of Faraday's law}. In ref.~\cite{Sieberer:2016lat} the electric field $\mathbf{E}=-\nabla\phi-\mathbf{A}$ contains no time derivative of the vector potential. Faraday's law is then the modified relation $\nabla\times\mathbf{E}+B/D=0$, which encodes a relaxational, non-conserving density. In our dual, $E_i=\pa_tb_i-\pa_ib_0$ is a standard electric field, and Faraday's law is the exact Bianchi identity $\pa_tB-\eps_{ij}\pa_iE_j=0$, which reflects exact charge conservation.

A natural next step is a system with both a conserved density and a compact phase, such as a superfluid film with normal-fluid diffusion, or a lattice regularization of the present dual that admits vortices. Its dual would have to treat the physical and response sectors at the same time.

\acknowledgments
A.B. is supported by the Polish National Agency for Academic Exchange (NAWA) under the Ulam NAWA Programme, agreement No. BNI/ULM/2024/1/00152/U/00001. E.F. and P.S. are supported in part by the Polish National Science Centre (NCN)
Sonata Bis grant 2019/34/E/ST3/00405. F.P.-B. is supported by the NCN Sonata Bis
grant 2024/54/E/ST2/00481. 

\appendix
\section{Noise kernel of a two-dimensional fluid}
\label{app:noise}

A symmetric $2\times2$ stress $\xi_{ij}$ has three components. It is convenient to use the trace $\xi_{kk}$ and the two traceless components $\xi^T_{xx}=\tfrac12(\xi_{xx}-\xi_{yy})$ and $\xi_{xy}$. From eq.~\eqref{eq:fluid-noise} (dropping the $\delta^{(3)}$),
\begin{equation}
\langle\xi_{kk}\xi_{ll}\rangle = 8T_0\zeta,\qquad
\langle\xi^T_{xx}\xi^T_{xx}\rangle = \langle\xi_{xy}\xi_{xy}\rangle = 2T_0\eta,
\end{equation}
and all cross-correlations vanish. For example, $\langle\xi_{xx}\xi_{xx}\rangle=2T_0(\eta+\zeta)$ and $\langle\xi_{xx}\xi_{yy}\rangle=2T_0(\zeta-\eta)$ combine to $\tfrac14\langle(\xi_{xx}-\xi_{yy})^2\rangle=2T_0\eta$. On the other hand, $q^Tq^T=2(q^T_{xx})^2+2q_{xy}^2$. The weight of eq.~\eqref{eq:fluid-SP} is therefore
\begin{equation}
\exp\Big[-\frac{(q^T_{xx})^2}{4T_0\eta}-\frac{q_{xy}^2}{4T_0\eta}-\frac{(q_{kk})^2}{16T_0\zeta}\Big],
\end{equation}
whose variances are $2T_0\eta$, $2T_0\eta$ and $8T_0\zeta$. These coincide with the correlators above, so the first-order Gaussian is exactly the distribution of the stress noise.

\section{Symmetric conserved tensors in three dimensions}
\label{app:poincare}

We sketch the derivation of eq.~\eqref{eq:T-from-h}. The $\eps$ symbols carry the conventions of section~\ref{sec:intro}, $\eps^{012}=+1$ and $\eps_{012}=-1$. The metric enters only through the overall sign of the contraction identity used below, which drops out of the homogeneous equations it produces, so the Euclidean proof of the Beltrami representation carries over verbatim. On a contractible patch, $\pa_\mu T^{\mu\nu}=0$ for each fixed $\nu$ implies, by the Poincar\'e lemma for vectors,
\begin{equation}
T^{\mu\nu} = \eps^{\mu\alpha\beta}\,\pa_\alpha b_\beta{}^\nu
\end{equation}
for some $b_\beta{}^\nu$, defined up to $b_\beta{}^\nu\to b_\beta{}^\nu+\pa_\beta c^\nu$. Symmetry, $\eps_{\lambda\mu\nu}T^{\mu\nu}=0$, together with $\eps_{\lambda\mu\nu}\eps^{\mu\alpha\beta}=\delta_\nu^\beta\delta_\lambda^\alpha-\delta_\nu^\alpha\delta_\lambda^\beta$, becomes
\begin{equation}
\pa_\nu\big(b_\lambda{}^\nu - \delta_\lambda^\nu\,b\big) = 0,\qquad b\equiv b_\nu{}^\nu .
\end{equation}
For each $\lambda$ this is again a conservation law, so $b_\lambda{}^\nu-\delta_\lambda^\nu b=\eps^{\nu\gamma\delta}\pa_\gamma c_{\lambda\delta}$. The freedom $b_\beta{}^\nu\to b_\beta{}^\nu+\pa_\beta c^\nu$ can be used to remove the antisymmetric part of $c_{\lambda\delta}$. Substituting back, the trace terms drop out of $\eps^{\mu\alpha\beta}\pa_\alpha b_\beta{}^\nu$, and one arrives at eq.~\eqref{eq:T-from-h} with $h_{\beta\delta}=c_{(\beta\delta)}$. Conversely, eq.~\eqref{eq:T-from-h} is symmetric because $h$ is symmetric and derivatives commute. It is conserved because $\eps^{\mu\alpha\beta}\pa_\mu\pa_\alpha=0$, and it is invariant under eq.~\eqref{eq:diffeo} for the same reason.

The components in eq.~\eqref{eq:fluid-dictionary} follow from $\eps^{0ab}=\eps_{ab}$, $\eps^{i0b}=-\eps_{ib}$ and $\eps^{ia0}=\eps_{ia}$. For example,
\begin{equation}
T^{0i} = -\eps_{ab}\eps_{ij}\,\pa_a\big(\pa_t h_{bj}-\pa_j h_{0b}\big) = -\eps_{ab}\eps_{ij}\,\pa_a\cA_{bj} = \pa_j\cA_{ij}-\pa_i\cA_{kk} = \cB_i,
\end{equation}
where we used $\eps_{ab}\pa_a\pa_b h_{0j}=0$ and $\eps_{ab}\eps_{ij}=\delta_{ai}\delta_{bj}-\delta_{aj}\delta_{bi}$.

\section{The linearized SK action of a viscous fluid in the Landau frame}
\label{app:linear}

In this appendix we derive the Landau-frame action~\eqref{eq:fluid-SGL} from the general Schwinger--Keldysh effective action of a relativistic fluid at leading dissipative order~\cite{Crossley:2015evo,Glorioso:2018wxw,Glorioso:2017fpd}. By \emph{leading dissipative order} we mean the following. As for diffusion (section~\ref{sec:diff-SK}), the classical action is a joint expansion in derivatives and in $a$-fields, with each additional power of the $a$-fields counted like an additional derivative. For a fluid the lowest order is the ideal action, which is linear in the $a$-fields, contains no derivatives of the local temperature and velocity, and already propagates sound, but has neither dissipation nor noise. For diffusion the corresponding ideal term gives only $\pa_tn=0$, so dissipation is needed for any dynamics. Leading dissipative order adds the terms of the next order: the dissipative terms, linear in the $a$-fields and of first order in derivatives of the temperature and velocity, and the noise terms, quadratic in the $a$-fields and with no such derivatives. It is the lowest order at which dissipation and noise appear, and DKMS relates the two.

We first recall the field content of the fluid-worldvolume formulation and its physical-spacetime form, and specialize both to small fluctuations about global equilibrium. We then expand the first-order action to quadratic order in the fluctuations, impose DKMS, and perform a field redefinition to the Landau frame. We keep the number of spatial dimensions $n=d-1$ general and set $n=2$ at the end. We use the mostly-plus Minkowski metric, denoted $\eta^{\mu\nu}$ (it appears only in $\Delta^{\mu\nu}$ and should not be confused with the shear viscosity $\eta$), and $\beta_0=1/T_0$.

\subsection{Fluid variables for small fluctuations about equilibrium}

The dynamical fields are two embeddings $X_1^\mu(\sigma)$ and $X_2^\mu(\sigma)$ of the fluid worldvolume, with coordinates $\sigma^M=(\sigma^0,\sigma^i)$, into physical spacetime~\cite{Crossley:2015evo,Glorioso:2018wxw}. In the classical limit, one writes $X_{1,2}^\mu=X^\mu\pm\tfrac{\hbar}{2}X_a^\mu$ and keeps the leading order in $\hbar$, after which we set $\hbar=1$. $X^\mu(\sigma)$ can be understood as the (redundant) Goldstones of the $r$-translations and $X_a^\mu(\sigma)$ as the Goldstones of the $a$-translations~\cite{Firat:2025,Akyuz:2023lsm}. We assume, as usual, that $X^\mu$ is invertible, with inverse $\sigma^M(x)$. We use this map to pull back all worldvolume fields to physical spacetime, e.g.\ $\hat X_a^\mu(x)\equiv X_a^\mu(\sigma(x))$. The worldvolume time direction is aligned with the thermal circle, so the local inverse-temperature vector is
\begin{equation}
\beta^\mu(x)=\beta_0\,\frac{\pa X^\mu}{\pa\sigma^0}\bigg|_{\sigma=\sigma(x)} .
\end{equation}
Its norm and direction define the local temperature and velocity of the fluid,
\begin{equation}
\beta(x)=\sqrt{-\beta^\mu\beta_\mu}=\frac{1}{T(x)},\qquad u^\mu(x)=\frac{\beta^\mu(x)}{\beta(x)},\qquad u^\mu u_\mu=-1 .
\end{equation}
The $a$-type embedding enters the physical-spacetime formulation through its pull-back $\hat X_a^\mu(x)$, and only through the symmetric combination
\begin{equation}
G_{a\mu\nu}=\pa_\mu\hat X_{a\nu}+\pa_\nu\hat X_{a\mu} .
\end{equation}
In physical spacetime the classical theory is therefore a functional of $\beta(x)$, $u^\mu(x)$ and $\hat X_a^\mu(x)$. The fluid worldvolume is defined only up to the relabelings
\begin{equation}
\sigma^M\to\sigma^M+\xi^M(\sigma),\qquad \pa_0\xi^M=0,
\label{eq:relabel}
\end{equation}
which preserve the thermal circle. They act as a gauge redundancy, and the action must be invariant under them. Since $\pa/\pa\sigma^0$ is unchanged by eq.~\eqref{eq:relabel} and $X_a^\mu$ transforms as a worldvolume scalar, $\beta^\mu(x)$ and $\hat X_a^\mu(x)$ are invariant, and the physical-spacetime formulation is manifestly invariant.

Global equilibrium is $X^\mu(\sigma)=\delta^\mu_M\sigma^M$ and $X_a^\mu=0$, so that $\beta=\beta_0$ and $u^\mu=\delta^\mu_0$. We parametrize the fluctuations as
\begin{equation}
X^\mu(\sigma)=\delta^\mu_M\sigma^M+\pi_r^\mu(\sigma),\qquad X_a^\mu(\sigma)=\pi_a^\mu(\sigma).
\end{equation}
Both $\pi_r^\mu$ and $\pi_a^\mu$ are small, and we count them as of the same order. In the expansion below we display the term of order $\pi_r\pi_a$ only to show that it does not contribute to the quadratic action. The inverse map is $\sigma^M(x)=\delta^M_\mu\big(x^\mu-\pi_r^\mu(x)\big)+O(\pi_r^2)$, so that
\begin{equation}
\hat X_a^\mu(x)=\pi_a^\mu(x)-\pi_r^\lambda(x)\,\pa_\lambda\pi_a^\mu(x)+O(\pi_r^2\pi_a),
\end{equation}
with all fields on the right-hand side evaluated at the physical point $x$. To linear order, $\beta^\mu=\beta_0\big(\delta^\mu_0+\pa_t\pi_r^\mu\big)$, which gives $\beta=\beta_0(1-\alpha)$, $u^0=1$ and $u^i=v^i$, with
\begin{equation}
\alpha\equiv\pa_t\pi_{r0},\qquad v^i\equiv\pa_t\pi_r^i,\qquad \vartheta\equiv\pa_iv^i,\qquad
\tau_{ij}\equiv\pa_iv_j+\pa_jv_i-\tfrac{2}{n}\delta_{ij}\vartheta .
\end{equation}
At linear order in the fluctuations, the relabelings~\eqref{eq:relabel} act as
\begin{equation}
\pi_r^\mu(x)\to\pi_r^\mu(x)-\xi^\mu(x),\qquad \pi_a^\mu(x)\to\pi_a^\mu(x),\qquad \pa_t\xi^\mu=0,
\label{eq:relabel-lin}
\end{equation}
where $\xi^\mu=\delta^\mu_M\xi^M$. The transformation of $\pi_r^\mu$ also contains the field-dependent term $\pi_r^i\pa_i\xi^\mu$ at linear order in fields. However, its effect on the quadratic action is compensated by the field-independent shift of the cubic action. Therefore, the quadratic action must be invariant under eq.~\eqref{eq:relabel-lin} alone, and it can depend on $\pi_r^\mu$ only through its time derivatives, that is, through $\alpha$ and $v^i$. This is the same redundancy we met in the diffusive case, eq.~\eqref{eq:diag-shift}.

\subsection{Schwinger--Keldysh action for linearized viscous fluids}

At leading dissipative order and in the classical limit, the physical-spacetime action is~\cite{Crossley:2015evo,Glorioso:2018wxw} $S=\int\dd^dx\,(\mathcal{L}_1+\mathcal{L}_2)$, with
\begin{equation}
\mathcal{L}_1=\tfrac12T_0^{\mu\nu}G_{a\mu\nu},\qquad
\mathcal{L}_2=\tfrac12T_1^{\mu\nu}G_{a\mu\nu}+\tfrac{\ii}{4}W_0^{\mu\alpha\nu\beta}G_{a\mu\nu}G_{a\alpha\beta}.
\end{equation}
Here $T_0^{\mu\nu}=\epsilon_0(\beta)u^\mu u^\nu+p_0(\beta)\Delta^{\mu\nu}$ is the ideal stress tensor, $\Delta^{\mu\nu}=\eta^{\mu\nu}+u^\mu u^\nu$, and
\begin{gather}
T_1^{\mu\nu}=h_\epsilon u^\mu u^\nu+h_p\Delta^{\mu\nu}+2u^{(\mu}q^{\nu)}-\eta\,\sigma^{\mu\nu},\\
h_\epsilon=f_{11}\beta^{-1}\mathrm{D}\beta+f_{12}\theta,\qquad
h_p=f_{21}\beta^{-1}\mathrm{D}\beta-f_{22}\theta,\\
q^\mu=-\lambda_1\mathrm{D}u^\mu+\lambda_5\Delta^{\mu\nu}\beta^{-1}\pa_\nu\beta,
\end{gather}
with $\mathrm{D}\equiv u^\mu\pa_\mu$, $\theta=\pa_\mu u^\mu$ and the transverse traceless shear tensor
\begin{equation}
\sigma^{\mu\nu}=\Delta^{\mu\lambda}\Delta^{\nu\rho}\Big(\pa_\lambda u_\rho+\pa_\rho u_\lambda-\tfrac{2}{n}\,\eta_{\lambda\rho}\,\pa_\alpha u^\alpha\Big).
\end{equation}
The noise tensor is the most general one built from $u^\mu$ and $\Delta^{\mu\nu}$,
\begin{equation}
\begin{aligned}
W_0^{\mu\alpha\nu\beta}={}&s_{11}u^\mu u^\nu u^\alpha u^\beta+s_{22}\Delta^{\mu\nu}\Delta^{\alpha\beta}-s_{12}\big(u^\mu u^\nu\Delta^{\alpha\beta}+u^\alpha u^\beta\Delta^{\mu\nu}\big)\\
&+2r_{11}\big(u^\mu u^{(\alpha}\Delta^{\beta)\nu}+u^\nu u^{(\alpha}\Delta^{\beta)\mu}\big)+4r\Big(\Delta^{\alpha(\mu}\Delta^{\nu)\beta}-\tfrac1n\Delta^{\mu\nu}\Delta^{\alpha\beta}\Big).
\end{aligned}
\end{equation}
All coefficients are functions of $\beta$. The action depends on the response fields only through the symmetric $G_{a\mu\nu}$.

Since $G_a$ is at least linear in $\pi_a$, $T_0$ and $T_1$ are needed to first order in $\pi_r$, and $W_0$ only at equilibrium. The pull-back corrections $\hat X_a-\pi_a=O(\pi_r\pi_a)$ only generate total derivatives at this order, because they multiply the constant equilibrium stress, so we discard them. With the $a$-type structures
\begin{equation}
\mathsf{A}\equiv\pa_t\pi_{a0},\quad
\mathsf{B}_i\equiv\pa_t\pi_{ai}+\pa_i\pi_{a0},\quad
\mathsf{C}\equiv\pa_i\pi_{ai},\quad
\mathsf{E}_{ij}\equiv\pa_i\pi_{aj}+\pa_j\pi_{ai}-\tfrac{2}{n}\delta_{ij}\mathsf{C},
\label{eq:a-structures}
\end{equation}
the quadratic action is $S^{(2)}=\int\dd^dx\,\big(\mathcal{L}^{(2)}_{\rm id}+\mathcal{L}_{\rm diss}+\ii\mathcal{Q}\big)$, with
\begin{align}
\mathcal{L}^{(2)}_{\rm id}&=-\beta_0\epsilon_0'\,\alpha\mathsf{A}+w_0\,v^i\mathsf{B}_i-\beta_0p_0'\,\alpha\mathsf{C},\\
\mathcal{L}_{\rm diss}&=(-f_{11}\pa_t\alpha+f_{12}\vartheta)\mathsf{A}+(-\lambda_1\pa_t v_i-\lambda_5\pa_i\alpha)\mathsf{B}_i+(-f_{21}\pa_t\alpha-f_{22}\vartheta)\mathsf{C}-\tfrac{\eta}{2}\tau_{ij}\mathsf{E}_{ij},\\
\mathcal{Q}&=s_{11}\mathsf{A}^2-2s_{12}\mathsf{A}\mathsf{C}+s_{22}\mathsf{C}^2+r_{11}\mathsf{B}_i\mathsf{B}_i+r\,\mathsf{E}_{ij}\mathsf{E}_{ij}.
\end{align}
Here $w_0=\bar\epsilon_0+\bar p_0$, with $\bar\epsilon_0\equiv\epsilon_0(\beta_0)$ and $\bar p_0\equiv p_0(\beta_0)$, primes denote $\pa/\pa\beta$ at $\beta_0$, and all coefficients are evaluated at $\beta_0$. As anticipated, the quadratic action depends on $\pi_r$ only through $\alpha$ and $v^i$, in agreement with eq.~\eqref{eq:relabel-lin}.

\subsection{Dynamical KMS symmetry}

In the classical limit and for $\Theta=\mathcal T$, the DKMS transformation of the physical-spacetime fields is~\cite{Glorioso:2018wxw}
\begin{equation}
\begin{aligned}
\tilde\beta^0(x)&=\beta^0(-t,\mathbf{x}),&\qquad \tilde X_a^0(x)&=-\hat X_a^0(-t,\mathbf{x})-\ii\beta^0(-t,\mathbf{x})+\ii\beta_0,\\
\tilde\beta^i(x)&=-\beta^i(-t,\mathbf{x}),&\qquad \tilde X_a^i(x)&=\hat X_a^i(-t,\mathbf{x})+\ii\beta^i(-t,\mathbf{x}).
\end{aligned}
\end{equation}
The time components $X_a^0$ and the spatial components $\beta^i\propto u^i$ are $\mathcal T$-odd, and $X_a^i$ and $\beta^0$ are $\mathcal T$-even. The constant term in $\tilde X_a^0$ ensures that global equilibrium is mapped to itself. For small fluctuations, $\beta^\mu=\beta_0(\delta^\mu_0+\pa_t\pi_r^\mu)$ and $\hat X_a^\mu=\pi_a^\mu+O(\pi_r\pi_a)$. The field-independent terms cancel, and at the order needed for the quadratic action the transformation becomes
\begin{equation}
\begin{aligned}
\tilde\pi_r^0(x)&=-\pi_r^0(-t,\mathbf{x}),&\qquad \tilde\pi_a^0(x)&=-\pi_a^0(-t,\mathbf{x})+\ii\beta_0\,\pa_t\pi_r^0(-t,\mathbf{x}),\\
\tilde\pi_r^i(x)&=\pi_r^i(-t,\mathbf{x}),&\qquad \tilde\pi_a^i(x)&=\pi_a^i(-t,\mathbf{x})-\ii\beta_0\,\pa_t\pi_r^i(-t,\mathbf{x}).
\end{aligned}
\end{equation}
Requiring invariance up to total derivatives gives the thermodynamic relation $w_0=-\beta_0p_0'$, the Onsager relations $\lambda_1=\lambda_5$ and $f_{21}=-f_{12}$, and the fluctuation--dissipation relations
\begin{equation}
s_{11}=\frac{f_{11}}{\beta_0},\qquad s_{12}=\frac{f_{12}}{\beta_0},\qquad s_{22}=\frac{f_{22}}{\beta_0},\qquad r_{11}=\frac{\lambda_1}{\beta_0},\qquad r=\frac{\eta}{2\beta_0}.
\end{equation}
These relations coincide with those of ref.~\cite{Glorioso:2018kcp}. Positivity of $\mathrm{Im}\,S$ requires $\eta,\lambda_1\ge0$, $f_{11},f_{22}\ge0$ and $f_{11}f_{22}\ge f_{12}^2$.

\subsection{Landau frame}

Define
\begin{equation}
c_s^2\equiv\frac{p_0'}{\epsilon_0'}=-\frac{w_0}{\beta_0\epsilon_0'},\qquad
\zeta\equiv f_{22}+2c_s^2f_{12}+c_s^4f_{11},\qquad
\gamma\equiv\frac{f_{12}+c_s^2f_{11}}{\beta_0\epsilon_0'} .
\label{eq:zetaL}
\end{equation}
$\zeta$ is the frame-invariant bulk viscosity~\cite{Kovtun:2012rj}: on the ideal equations of motion $\pa_t\alpha=-c_s^2\vartheta$, we have $h_p-c_s^2h_\epsilon=-\zeta\vartheta$. As the shift redundancy~\eqref{eq:diag-shift} did for diffusion, the redundancy~\eqref{eq:relabel-lin} lets us trade the shift-invariant combinations of $\pi_r^\mu$ for independent $r$-type matter fields, $\alpha$ and $v^i$, which transform linearly. In terms of these variables, we perform the local field redefinition, at the order retained,
\begin{equation}
\begin{aligned}
\alpha&=\alpha'+\frac{1}{\beta_0\epsilon_0'}\big(-f_{11}\pa_t\alpha'+f_{12}\vartheta'\big)+\frac{\ii}{\beta_0^2\epsilon_0'}\Big[f_{11}\mathsf{A}'-(2f_{12}+c_s^2f_{11})\,\mathsf{C}'\Big],\\
v^i&=v'^i+\frac{\lambda_1}{w_0}\big(\pa_t v'^i+\pa_i\alpha'\big)-\frac{\ii\lambda_1}{\beta_0w_0}\,\mathsf{B}'_i,\\
\pi_{a0}&=\pi'_{a0}-\gamma\,\mathsf{C}',\qquad \pi_{ai}=\pi'_{ai},
\end{aligned}
\label{eq:Landau-redef}
\end{equation}
where $\mathsf{A}'=\pa_t\pi'_{a0}$, $\mathsf{B}'_i=\pa_t\pi'_{ai}+\pa_i\pi'_{a0}$ and $\mathsf{C}'=\pa_i\pi'_{ai}$. The first-derivative terms in the $r$-sector remove the frame-dependent corrections to the energy density and energy flux. The terms proportional to $\ii\pi'_a$ reorganize the noise. The shift of $\pi_{a0}$ removes a term proportional to the ideal equations of motion. The result is
\begin{equation}
\begin{aligned}
S^{(2)}_{\rm Lan}=\int\dd^dx\,\Big\{&-\beta_0\epsilon_0'\,\alpha'\pa_t\pi'_{a0}+w_0\,v'^i\mathsf{B}'_i-\beta_0p_0'\,\alpha'\mathsf{C}'-\zeta\,\vartheta'\mathsf{C}'-\frac{\eta}{2}\tau'_{ij}\mathsf{E}'_{ij}\\
&+\ii\frac{\zeta}{\beta_0}(\mathsf{C}')^2+\ii\frac{\eta}{2\beta_0}\mathsf{E}'_{ij}\mathsf{E}'_{ij}\Big\}.
\end{aligned}
\label{eq:S-Landau}
\end{equation}
Only the physical shear and bulk viscosities survive, in both the dissipative and the noise sector. In particular, the noise has no support in the $T^{0\nu}$ channels, which is the property used in section~\ref{sec:fluid}.

The redefinition~\eqref{eq:Landau-redef} does not appear to commute with DKMS, because its $r$-sector contains $\ii\pi'_a$. However, the Landau-frame coefficients satisfy the same DKMS relations as before, with $f^{\rm Lan}_{11}=f^{\rm Lan}_{12}=f^{\rm Lan}_{21}=\lambda^{\rm Lan}_{1}=\lambda^{\rm Lan}_{5}=0$, $f^{\rm Lan}_{22}=\zeta$, $s^{\rm Lan}_{22}=\zeta/\beta_0$ and $r^{\rm Lan}=\eta/(2\beta_0)$. Therefore eq.~\eqref{eq:S-Landau} is invariant under the standard DKMS rules applied to the primed fields. This manifest invariance is special to leading dissipative order~\cite{Glorioso:2017fpd}. At the linearized level, eq.~\eqref{eq:Landau-redef} is a linear map with constant coefficients, so it cannot generate field-dependent terms in the measure. It is block triangular: the $a$-fields transform among themselves with unit diagonal, $\pi_{a0}=\pi'_{a0}-\gamma\,\mathsf{C}'$ and $\pi_{ai}=\pi'_{ai}$, while the $r$-fields receive in addition shifts proportional to $\ii\pi'_a$. The Jacobian is therefore the functional determinant of the $r$-block alone. This is a field-independent constant, and it is nonvanishing within the regime of validity of the derivative expansion, since the block is $1+O(\pa)$. Therefore this contribution cancels in normalized correlation functions. The subtleties with the measure discussed in ref.~\cite{Glorioso:2017fpd} concern nonlinear field redefinitions, which are not needed here.

\paragraph{Matching to eq.~\eqref{eq:fluid-SGL}.} Set $n=2$ and define the Landau-frame densities and response fields
\begin{equation}
e\equiv-\beta_0\epsilon_0'\,\alpha',\qquad g_i\equiv w_0\,v'_i,\qquad \psi_\nu\equiv-\pi'_{a\nu}.
\end{equation}
Using $w_0=-\beta_0p_0'$ and $c_s^2=-w_0/(\beta_0\epsilon_0')$, one finds $-\beta_0p_0'\alpha'=c_s^2e$, $\zeta\vartheta'=(\zeta/w_0)\pa_kg_k$ and $\tau'_{ij}=S_{ij}[g]/w_0$. Up to total derivatives, eq.~\eqref{eq:S-Landau} becomes eq.~\eqref{eq:fluid-SGL}, with $w=w_0$ and $\Pc_{ij}$ as in eq.~\eqref{eq:Pic}. Under this map the standard DKMS rules for the primed fields become eq.~\eqref{eq:fluid-DKMS}: the shifts $\ii\beta_0\pa_t\pi'^\mu_r$ are $\ii\beta_0$ times $\alpha'=c_s^2e/w_0=\mu_e$ and $v'_i=g_i/w_0$.

\bibliographystyle{JHEP}
\bibliography{refs}

\providecommand{\href}[2]{#2}\begingroup\raggedright\begin{thebibliography}{10}

\bibitem{Nussinov:2009symmetry}
Z.~Nussinov and G.~Ortiz, \emph{{A symmetry principle for topological quantum order}}, \href{https://doi.org/10.1016/j.aop.2008.11.002}{\emph{Annals Phys.} {\bfseries 324} (2009) 977} [\href{https://arxiv.org/abs/cond-mat/0702377}{{\ttfamily cond-mat/0702377}}].

\bibitem{Gaiotto:2014kfa}
D.~Gaiotto, A.~Kapustin, N.~Seiberg and B.~Willett, \emph{{Generalized Global Symmetries}}, \href{https://doi.org/10.1007/JHEP02(2015)172}{\emph{JHEP} {\bfseries 02} (2015) 172} [\href{https://arxiv.org/abs/1412.5148}{{\ttfamily 1412.5148}}].

\bibitem{McGreevy:2022oyu}
J.~McGreevy, \emph{{Generalized Symmetries in Condensed Matter}}, \href{https://doi.org/10.1146/annurev-conmatphys-040721-021029}{\emph{Ann. Rev. Condensed Matter Phys.} {\bfseries 14} (2023) 57} [\href{https://arxiv.org/abs/2204.03045}{{\ttfamily 2204.03045}}].

\bibitem{Gomes:2023ahz}
P.R.S.~Gomes, \emph{{An introduction to higher-form symmetries}}, \href{https://doi.org/10.21468/SciPostPhysLectNotes.74}{\emph{SciPost Phys. Lect. Notes} {\bfseries 74} (2023) 1} [\href{https://arxiv.org/abs/2303.01817}{{\ttfamily 2303.01817}}].

\bibitem{Grozdanov:2016tdf}
S.~Grozdanov, D.M.~Hofman and N.~Iqbal, \emph{{Generalized global symmetries and dissipative magnetohydrodynamics}}, \href{https://doi.org/10.1103/PhysRevD.95.096003}{\emph{Phys. Rev. D} {\bfseries 95} (2017) 096003} [\href{https://arxiv.org/abs/1610.07392}{{\ttfamily 1610.07392}}].

\bibitem{Hernandez:2017mch}
J.~Hernandez and P.~Kovtun, \emph{{Relativistic magnetohydrodynamics}}, \href{https://doi.org/10.1007/JHEP05(2017)001}{\emph{JHEP} {\bfseries 05} (2017) 001} [\href{https://arxiv.org/abs/1703.08757}{{\ttfamily 1703.08757}}].

\bibitem{Armas:2018ibg}
J.~Armas, J.~Gath, A.~Jain and A.V.~Pedersen, \emph{{Dissipative hydrodynamics with higher-form symmetry}}, \href{https://doi.org/10.1007/JHEP05(2018)192}{\emph{JHEP} {\bfseries 05} (2018) 192} [\href{https://arxiv.org/abs/1803.00991}{{\ttfamily 1803.00991}}].

\bibitem{Armas:2018zbe}
J.~Armas and A.~Jain, \emph{{Magnetohydrodynamics as superfluidity}}, \href{https://doi.org/10.1103/PhysRevLett.122.141603}{\emph{Phys. Rev. Lett.} {\bfseries 122} (2019) 141603} [\href{https://arxiv.org/abs/1808.01939}{{\ttfamily 1808.01939}}].

\bibitem{Glorioso:2018kcp}
P.~Glorioso and D.T.~Son, \emph{{Effective field theory of magnetohydrodynamics from generalized global symmetries}},  \href{https://arxiv.org/abs/1811.04879}{{\ttfamily 1811.04879}}.

\bibitem{Vardhan:2024qdi}
S.~Vardhan, S.~Grozdanov, S.~Leutheusser and H.~Liu, \emph{{Effective field theories of dissipative fluids with one-form symmetries}}, \href{https://doi.org/10.1007/JHEP05(2025)184}{\emph{JHEP} {\bfseries 05} (2025) 184} [\href{https://arxiv.org/abs/2408.12868}{{\ttfamily 2408.12868}}].

\bibitem{Salcedo:2024smn}
S.A.~Salcedo, T.~Colas and E.~Pajer, \emph{{An Open Effective Field Theory for light in a medium}}, \href{https://doi.org/10.1007/JHEP03(2025)138}{\emph{JHEP} {\bfseries 03} (2025) 138} [\href{https://arxiv.org/abs/2412.12299}{{\ttfamily 2412.12299}}].

\bibitem{Yoshimura:2026}
G.~Yoshimura, Y.~Akamatsu and Y.~Hirono, \emph{{Effective field theory for dissipative photons from higher-form symmetries}}, \href{https://doi.org/10.1007/JHEP06(2026)051}{\emph{JHEP} {\bfseries 06} (2026) 051} [\href{https://arxiv.org/abs/2601.00605}{{\ttfamily 2601.00605}}].

\bibitem{Grozdanov:2018ewh}
S.~Grozdanov and N.~Poovuttikul, \emph{{Generalized global symmetries in states with dynamical defects: The case of the transverse sound in field theory and holography}}, \href{https://doi.org/10.1103/PhysRevD.97.106005}{\emph{Phys. Rev. D} {\bfseries 97} (2018) 106005} [\href{https://arxiv.org/abs/1801.03199}{{\ttfamily 1801.03199}}].

\bibitem{Armas:2019sbe}
J.~Armas and A.~Jain, \emph{{Viscoelastic hydrodynamics and holography}}, \href{https://doi.org/10.1007/JHEP01(2020)126}{\emph{JHEP} {\bfseries 01} (2020) 126} [\href{https://arxiv.org/abs/1908.01175}{{\ttfamily 1908.01175}}].

\bibitem{Hofman:2018lfz}
D.M.~Hofman and N.~Iqbal, \emph{{Goldstone modes and photonization for higher form symmetries}}, \href{https://doi.org/10.21468/SciPostPhys.6.1.006}{\emph{SciPost Phys.} {\bfseries 6} (2019) 006} [\href{https://arxiv.org/abs/1802.09512}{{\ttfamily 1802.09512}}].

\bibitem{Delacretaz:2019brr}
L.V.~Delacr\'etaz, D.M.~Hofman and G.~Mathys, \emph{{Superfluids as Higher-form Anomalies}}, \href{https://doi.org/10.21468/SciPostPhys.8.3.047}{\emph{SciPost Phys.} {\bfseries 8} (2020) 047} [\href{https://arxiv.org/abs/1908.06977}{{\ttfamily 1908.06977}}].

\bibitem{Xu:2026pvd}
C.~Xu and M.P.A.~Fisher, \emph{{Particle-Vortex Duality of Hydrodynamics}},  \href{https://arxiv.org/abs/2608.02732}{{\ttfamily 2608.02732}}.

\bibitem{Huang:2024rml}
X.~Huang, M.~Qi, J.-H.~Zhang and A.~Lucas, \emph{{Hydrodynamics as the effective field theory of strong-to-weak spontaneous symmetry breaking}}, \href{https://doi.org/10.1103/PhysRevB.111.125147}{\emph{Phys. Rev. B} {\bfseries 111} (2025) 125147} [\href{https://arxiv.org/abs/2407.08760}{{\ttfamily 2407.08760}}].

\bibitem{Hauser:2026}
J.~Hauser, K.~Su, H.~Ha, J.~Lloyd, T.G.~Kiely, R.~Vasseur et~al., \emph{{Strong-to-weak symmetry breaking in open quantum systems: from discrete particles to continuum hydrodynamics}},  \href{https://arxiv.org/abs/2602.16045}{{\ttfamily 2602.16045}}.

\bibitem{Hohenberg:1977ym}
P.C.~Hohenberg and B.I.~Halperin, \emph{{Theory of Dynamic Critical Phenomena}}, \href{https://doi.org/10.1103/RevModPhys.49.435}{\emph{Rev. Mod. Phys.} {\bfseries 49} (1977) 435}.

\bibitem{Dasgupta:1981zz}
C.~Dasgupta and B.I.~Halperin, \emph{{Phase Transition in a Lattice Model of Superconductivity}}, \href{https://doi.org/10.1103/PhysRevLett.47.1556}{\emph{Phys. Rev. Lett.} {\bfseries 47} (1981) 1556}.

\bibitem{Fisher:1989zza}
M.P.A.~Fisher and D.H.~Lee, \emph{{Correspondence between two-dimensional bosons and a bulk superconductor in a magnetic field}}, \href{https://doi.org/10.1103/PhysRevB.39.2756}{\emph{Phys. Rev. B} {\bfseries 39} (1989) 2756}.

\bibitem{Kleinert:1989}
H.~Kleinert, \emph{{Gauge Fields in Condensed Matter, Vol. II: Stresses and Defects}}, World Scientific, Singapore (1989).

\bibitem{Beekman:2016szb}
A.J.~Beekman, J.~Nissinen, K.~Wu, K.~Liu, R.-J.~Slager, Z.~Nussinov et~al., \emph{{Dual gauge field theory of quantum liquid crystals in two dimensions}}, \href{https://doi.org/10.1016/j.physrep.2017.03.004}{\emph{Phys. Rept.} {\bfseries 683} (2017) 1} [\href{https://arxiv.org/abs/1603.04254}{{\ttfamily 1603.04254}}].

\bibitem{Wachtel:2016edu}
G.~Wachtel, L.M.~Sieberer, S.~Diehl and E.~Altman, \emph{{Electrodynamic duality and vortex unbinding in driven-dissipative condensates}}, \href{https://doi.org/10.1103/PhysRevB.94.104520}{\emph{Phys. Rev. B} {\bfseries 94} (2016) 104520} [\href{https://arxiv.org/abs/1604.01042}{{\ttfamily 1604.01042}}].

\bibitem{Sieberer:2016lat}
L.M.~Sieberer, G.~Wachtel, E.~Altman and S.~Diehl, \emph{{Lattice duality for the compact Kardar-Parisi-Zhang equation}}, \href{https://doi.org/10.1103/PhysRevB.94.104521}{\emph{Phys. Rev. B} {\bfseries 94} (2016) 104521} [\href{https://arxiv.org/abs/1604.01043}{{\ttfamily 1604.01043}}].

\bibitem{Crossley:2015evo}
M.~Crossley, P.~Glorioso and H.~Liu, \emph{{Effective field theory of dissipative fluids}}, \href{https://doi.org/10.1007/JHEP09(2017)095}{\emph{JHEP} {\bfseries 09} (2017) 095} [\href{https://arxiv.org/abs/1511.03646}{{\ttfamily 1511.03646}}].

\bibitem{Glorioso:2018wxw}
H.~Liu and P.~Glorioso, \emph{{Lectures on non-equilibrium effective field theories and fluctuating hydrodynamics}}, \href{https://doi.org/10.22323/1.305.0008}{\emph{PoS} {\bfseries TASI2017} (2018) 008} [\href{https://arxiv.org/abs/1805.09331}{{\ttfamily 1805.09331}}].

\bibitem{Chen-Lin:2018kfl}
X.~Chen-Lin, L.V.~Delacr\'etaz and S.A.~Hartnoll, \emph{{Theory of diffusive fluctuations}}, \href{https://doi.org/10.1103/PhysRevLett.122.091602}{\emph{Phys. Rev. Lett.} {\bfseries 122} (2019) 091602} [\href{https://arxiv.org/abs/1811.12540}{{\ttfamily 1811.12540}}].

\bibitem{Haehl:2015uoc}
F.M.~Haehl, R.~Loganayagam and M.~Rangamani, \emph{{The Fluid Manifesto: Emergent symmetries, hydrodynamics, and black holes}}, \href{https://doi.org/10.1007/JHEP01(2016)184}{\emph{JHEP} {\bfseries 01} (2016) 184} [\href{https://arxiv.org/abs/1510.02494}{{\ttfamily 1510.02494}}].

\bibitem{Esposito:2026diu}
A.~Esposito, A.~Nicolis and R.~Penco, \emph{{Effective Field Theories for Material Media}}, \href{https://doi.org/10.1016/j.physrep.2026.11.001}{\emph{Phys. Rept.} {\bfseries 1222} (2027) 1} [\href{https://arxiv.org/abs/2607.06666}{{\ttfamily 2607.06666}}].

\bibitem{Martin:1973zz}
P.C.~Martin, E.D.~Siggia and H.A.~Rose, \emph{{Statistical Dynamics of Classical Systems}}, \href{https://doi.org/10.1103/PhysRevA.8.423}{\emph{Phys. Rev. A} {\bfseries 8} (1973) 423}.

\bibitem{Janssen:1976}
H.-K.~Janssen, \emph{{On a Lagrangean for classical field dynamics and renormalization group calculations of dynamical critical properties}}, \href{https://doi.org/10.1007/BF01316547}{\emph{Z. Phys. B} {\bfseries 23} (1976) 377}.

\bibitem{DeDominicis:1976}
C.~De~Dominicis, \emph{{Techniques de renormalisation de la th\'eorie des champs et dynamique des ph\'enom\`enes critiques}}, \href{https://doi.org/10.1051/jphyscol:1976138}{\emph{J. Phys. Colloq.} {\bfseries 37} (1976) C1}.

\bibitem{LandauLifshitzFM}
L.D.~Landau and E.M.~Lifshitz, \emph{{Fluid Mechanics}}, Pergamon Press, Oxford, 2nd~ed. (1987).

\bibitem{Kovtun:2012rj}
P.~Kovtun, \emph{{Lectures on hydrodynamic fluctuations in relativistic theories}}, \href{https://doi.org/10.1088/1751-8113/45/47/473001}{\emph{J. Phys. A} {\bfseries 45} (2012) 473001} [\href{https://arxiv.org/abs/1205.5040}{{\ttfamily 1205.5040}}].

\bibitem{Delacretaz:2026owo}
L.V.~Delacr\'etaz, \emph{{Boulder Lectures on Thermal Dynamics and Hydrodynamic EFTs}},  [\href{https://arxiv.org/abs/2606.02391}{{\ttfamily 2606.02391}}].

\bibitem{Pretko:2017kvd}
M.~Pretko and L.~Radzihovsky, \emph{{Fracton-Elasticity Duality}}, \href{https://doi.org/10.1103/PhysRevLett.120.195301}{\emph{Phys. Rev. Lett.} {\bfseries 120} (2018) 195301} [\href{https://arxiv.org/abs/1711.11044}{{\ttfamily 1711.11044}}].

\bibitem{Tsaloukidis:2025}
L.~Tsaloukidis, F.~Pe\~na Ben\'itez and P.~Sur\'owka, \emph{{Nonequilibrium charge-vortex duality}}, \href{https://doi.org/10.1103/ln96-7j68}{\emph{Phys. Rev. B} {\bfseries 112} (2025) 104516} [\href{https://arxiv.org/abs/2503.09623}{{\ttfamily 2503.09623}}].

\bibitem{Kamenev:2011}
A.~Kamenev, \emph{{Field Theory of Non-Equilibrium Systems}}, Cambridge University Press, Cambridge (2011).

\bibitem{Buca:2012zz}
B.~Bu\v{c}a and T.~Prosen, \emph{{A note on symmetry reductions of the Lindblad equation: transport in constrained open spin chains}}, \href{https://doi.org/10.1088/1367-2630/14/7/073007}{\emph{New J. Phys.} {\bfseries 14} (2012) 073007} [\href{https://arxiv.org/abs/1203.0943}{{\ttfamily 1203.0943}}].

\bibitem{Albert:2014}
V.V.~Albert and L.~Jiang, \emph{{Symmetries and conserved quantities in Lindblad master equations}}, \href{https://doi.org/10.1103/PhysRevA.89.022118}{\emph{Phys. Rev. A} {\bfseries 89} (2014) 022118} [\href{https://arxiv.org/abs/1310.1523}{{\ttfamily 1310.1523}}].

\bibitem{Akyuz:2023lsm}
C.O.~Akyuz, G.~Goon and R.~Penco, \emph{{The Schwinger-Keldysh coset construction}}, \href{https://doi.org/10.1007/JHEP06(2024)004}{\emph{JHEP} {\bfseries 06} (2024) 004} [\href{https://arxiv.org/abs/2306.17232}{{\ttfamily 2306.17232}}].

\bibitem{Lessa:2024gcw}
L.A.~Lessa, R.~Ma, J.-H.~Zhang, Z.~Bi, M.~Cheng and C.~Wang, \emph{{Strong-to-Weak Spontaneous Symmetry Breaking in Mixed Quantum States}}, \href{https://doi.org/10.1103/PRXQuantum.6.010344}{\emph{PRX Quantum} {\bfseries 6} (2025) 010344} [\href{https://arxiv.org/abs/2405.03639}{{\ttfamily 2405.03639}}].

\bibitem{Gu:2024wgc}
D.~Gu, Z.~Wang and Z.~Wang, \emph{{Spontaneous symmetry breaking in open quantum systems: Strong, weak, and strong-to-weak}}, \href{https://doi.org/10.1103/3g6d-gn7b}{\emph{Phys. Rev. B} {\bfseries 112} (2025) 245123} [\href{https://arxiv.org/abs/2406.19381}{{\ttfamily 2406.19381}}].

\bibitem{Firat:2025}
E.~Firat, A.~Gomes, F.~Nardi, R.~Penco and R.~Rattazzi, \emph{{Schwinger-Keldysh effective theory of charge transport: redundancies and systematic $\omega/T$ expansion}}, \href{https://doi.org/10.1007/JHEP05(2026)079}{\emph{JHEP} {\bfseries 05} (2026) 079} [\href{https://arxiv.org/abs/2508.18346}{{\ttfamily 2508.18346}}].

\bibitem{Glorioso:2017fpd}
P.~Glorioso, M.~Crossley and H.~Liu, \emph{{Effective field theory of dissipative fluids (II): classical limit, dynamical KMS symmetry and entropy current}}, \href{https://doi.org/10.1007/JHEP09(2017)096}{\emph{JHEP} {\bfseries 09} (2017) 096} [\href{https://arxiv.org/abs/1701.07817}{{\ttfamily 1701.07817}}].

\bibitem{Sieberer:2015hba}
L.M.~Sieberer, A.~Chiocchetta, A.~Gambassi, U.C.~T{\"a}uber and S.~Diehl, \emph{{Thermodynamic Equilibrium as a Symmetry of the Schwinger-Keldysh Action}}, \href{https://doi.org/10.1103/PhysRevB.92.134307}{\emph{Phys. Rev. B} {\bfseries 92} (2015) 134307} [\href{https://arxiv.org/abs/1505.00912}{{\ttfamily 1505.00912}}].

\bibitem{Surowka:2017epz}
P.~Sur{\'o}wka and P.~Witkowski, \emph{{Symmetries in the path integral formulation of the Langevin dynamics}}, \href{https://doi.org/10.1103/PhysRevE.98.042140}{\emph{Phys. Rev. E} {\bfseries 98} (2018) 042140} [\href{https://arxiv.org/abs/1703.08192}{{\ttfamily 1703.08192}}].

\bibitem{Agarwal:1972}
G.S.~Agarwal, \emph{{Fluctuation-dissipation theorems for systems in non-thermal equilibrium and applications}}, \href{https://doi.org/10.1007/BF01570750}{\emph{Z. Phys.} {\bfseries 252} (1972) 25}.

\bibitem{Aron:2010}
C.~Aron, G.~Biroli and L.F.~Cugliandolo, \emph{{Symmetries of generating functionals of Langevin processes with colored multiplicative noise}}, {\emph{J. Stat. Mech.} (2010) P11018} [\href{https://arxiv.org/abs/1007.5059}{{\ttfamily 1007.5059}}].

\bibitem{Kadanoff:1963}
L.P.~Kadanoff and P.C.~Martin, \emph{{Hydrodynamic equations and correlation functions}}, \href{https://doi.org/10.1016/0003-4916(63)90078-2}{\emph{Annals Phys.} {\bfseries 24} (1963) 419}.

\bibitem{Landau:1957}
L.D.~Landau and E.M.~Lifshitz, \emph{{Hydrodynamic fluctuations}}, {\emph{Sov. Phys. JETP} {\bfseries 5} (1957) 512}.

\bibitem{Landry:2019iel}
M.J.~Landry, \emph{{The coset construction for non-equilibrium systems}}, \href{https://doi.org/10.1007/JHEP07(2020)200}{\emph{JHEP} {\bfseries 07} (2020) 200} [\href{https://arxiv.org/abs/1912.12301}{{\ttfamily 1912.12301}}].

\bibitem{Deser:1983tn}
S.~Deser, R.~Jackiw and G.~'t~Hooft, \emph{{Three-Dimensional Einstein Gravity: Dynamics of Flat Space}}, \href{https://doi.org/10.1016/0003-4916(84)90085-X}{\emph{Annals Phys.} {\bfseries 152} (1984) 220}.

\bibitem{Carlip:1998uc}
S.~Carlip, \emph{{Quantum Gravity in 2+1 Dimensions}}, Cambridge Monographs on Mathematical Physics, Cambridge University Press (1998).

\bibitem{Hinterbichler:2011tt}
K.~Hinterbichler, \emph{{Theoretical Aspects of Massive Gravity}}, \href{https://doi.org/10.1103/RevModPhys.84.671}{\emph{Rev. Mod. Phys.} {\bfseries 84} (2012) 671} [\href{https://arxiv.org/abs/1105.3735}{{\ttfamily 1105.3735}}].

\bibitem{Baier:2007ix}
R.~Baier, P.~Romatschke, D.T.~Son, A.O.~Starinets and M.A.~Stephanov, \emph{{Relativistic viscous hydrodynamics, conformal invariance, and holography}}, \href{https://doi.org/10.1088/1126-6708/2008/04/100}{\emph{JHEP} {\bfseries 04} (2008) 100} [\href{https://arxiv.org/abs/0712.2451}{{\ttfamily 0712.2451}}].

\bibitem{Bertolini:2022ijb}
E.~Bertolini and N.~Maggiore, \emph{{Maxwell theory of fractons}}, \href{https://doi.org/10.1103/PhysRevD.106.125008}{\emph{Phys. Rev. D} {\bfseries 106} (2022) 125008} [\href{https://arxiv.org/abs/2209.01485}{{\ttfamily 2209.01485}}].

\bibitem{Bertolini:2023juh}
E.~Bertolini, A.~Blasi, A.~Damonte and N.~Maggiore, \emph{{Gauging Fractons and Linearized Gravity}}, \href{https://doi.org/10.3390/sym15040945}{\emph{Symmetry} {\bfseries 15} (2023) 945} [\href{https://arxiv.org/abs/2304.10789}{{\ttfamily 2304.10789}}].

\bibitem{Afxonidis:2023pdq}
E.~Afxonidis, A.~Caddeo, C.~Hoyos and D.~Musso, \emph{{Fracton gravity from spacetime dipole symmetry}}, \href{https://doi.org/10.1103/PhysRevD.109.065013}{\emph{Phys. Rev. D} {\bfseries 109} (2024) 065013} [\href{https://arxiv.org/abs/2311.01818}{{\ttfamily 2311.01818}}].

\bibitem{Hirono:2022dci}
Y.~Hirono, M.~You, S.~Angus and G.Y.~Cho, \emph{{A symmetry principle for gauge theories with fractons}}, \href{https://doi.org/10.21468/SciPostPhys.16.2.050}{\emph{SciPost Phys.} {\bfseries 16} (2024) 050} [\href{https://arxiv.org/abs/2207.00854}{{\ttfamily 2207.00854}}].

\bibitem{Gromov:2019waa}
A.~Gromov and P.~Sur\'owka, \emph{{On duality between Cosserat elasticity and fractons}}, \href{https://doi.org/10.21468/SciPostPhys.8.4.065}{\emph{SciPost Phys.} {\bfseries 8} (2020) 065} [\href{https://arxiv.org/abs/1908.06984}{{\ttfamily 1908.06984}}].

\bibitem{Pea-Bentez2023}
F.~Pe{\~n}a-Ben{\'\i}tez, \emph{{Fractons, symmetric gauge fields and geometry}}, \href{https://doi.org/10.1103/PhysRevResearch.5.013101}{\emph{Phys. Rev. Res.} {\bfseries 5} (2023) 013101} [\href{https://arxiv.org/abs/2107.13884}{{\ttfamily 2107.13884}}].

\bibitem{Firat:2025thesis}
E.C.~Firat, \emph{{Hydrodynamics Through the Lens of Effective Field Theory: Superfluids, Perfect Fluids, and Charge Transport}}, Ph.D. thesis, Ecole Polytechnique, Lausanne, 2025.

\bibitem{Arcangeli:2025hotwater}
P.~Arcangeli, \emph{{The discovery of hot water: the Schwinger--Keldysh coset construction for dissipative fluids and superfluids at finite temperature}},  Master's thesis, {\'E}cole Polytechnique F{\'e}d{\'e}rale de Lausanne (EPFL), Lausanne, Switzerland, June, 2025.

\bibitem{Gallegos2023HydrodynamicsTorsion}
A.D.~Gallegos, U.~G{\"u}rsoy and A.~Yarom, \emph{{Hydrodynamics, spin currents and torsion}}, \href{https://doi.org/10.1007/JHEP05(2023)139}{\emph{JHEP} {\bfseries 05} (2023) 139} [\href{https://arxiv.org/abs/2203.05044}{{\ttfamily 2203.05044}}].

\end{thebibliography}\endgroup

\end{document}